\documentclass[aps,prd,reprint,nofootinbib,superscriptaddress]{revtex4-2}

\makeatletter
\protected\def\@endpefalse{\global\let\if@endpe\iffalse}
\makeatother

\usepackage{tabularx}

\usepackage{titlesec}

\usepackage{graphicx}%
\usepackage{dcolumn}%
\usepackage{bm}%
\usepackage[table,x11names,dvipsnames,table]{xcolor}
\usepackage{siunitx}
\usepackage{makecell}
\usepackage{amsmath}
\usepackage{etoolbox}
\usepackage{booktabs}
\usepackage{algorithm, algpseudocode}

\usepackage{bigstrut}
\usepackage{multirow}
\usepackage{tabularx}
\usepackage{listings}

\usepackage{pgffor}

\usepackage{xtab,afterpage,longtable}
\usepackage{braket}
\usepackage{mathtools}

\usepackage{hyperref}%

\newcommand{\figures}{figures/}
\newcommand{\AR}[1]{\ifthenelse{\equal{#1}{23}}{%
        \texttt{AR23}%
    }{%
        \ifthenelse{\equal{#1}{23+}}{%
            \texttt{AR23+}%
        }{%
             \ifthenelse{\equal{#1}{25}}{%
                \texttt{AR25}%
             }
             {%
                #1%
             }%
        }%
    }}

\begin{document}

\preprint{FERMILAB-PUB-26-0928-PPD}

\title{Modeling of GeV Charged-Current Neutrino-Argon Interactions with No Pions in the Short-Baseline Neutrino Program}%

\newcommand{\ABC}{Universidade Federal do ABC, Santo Andre, SP 09210-580, Brazil}
\newcommand{\ANL}{Argonne National Laboratory, Lemont, IL 60439, USA}
\newcommand{\Alfenas}{Universidade Federal de Alfenas, Pocos de Caldas, MG 37715-400, Brazil}
\newcommand{\BNL}{Brookhaven National Laboratory, Upton, NY 11973, USA}
\newcommand{\Bern}{Universit{\"a}t Bern, Bern CH-3012, Switzerland}
\newcommand{\Bologna}{INFN Sezione di Bologna and University, Bologna, Italy}
\newcommand{\CBPF}{Centro Brasileiro de Pesquisas F{\'\i}sicas (CBPF), Rio de Janeiro, RJ 22290-180, Brazil}
\newcommand{\CERN}{CERN, European Organization for Nuclear Research, 1211 Gen{\`e}ve 23, Switzerland}
\newcommand{\CIEMAT}{Centro de Investigaciones Energ{\'e}ticas, Medioambientales y Tecnol{\'o}gicas, Madrid E-28040, Spain}
\newcommand{\CINVESTAV}{Centro de Investigaci{\'o}n y de Estudios Avanzados del IPN (Cinvestav), Mexico City, Mexico}
\newcommand{\CSU}{Colorado State University, Fort Collins, CO 80523, USA}
\newcommand{\CTI}{Centro de Tecnologia da Informa{\c{c}}{\~a}o Renato Archer, Campinas, SP 13069-901, Brazil}
\newcommand{\Campinas}{Universidade Estadual de Campinas, Campinas, SP 13083-970, Brazil}
\newcommand{\Catania}{INFN Sezione di Catania and University, Catania, Italy}
\newcommand{\Chicago}{University of Chicago, Chicago, IL 60637, USA}
\newcommand{\Columbia}{Columbia University, New York, NY 10027, USA}
\newcommand{\Edinburgh}{University of Edinburgh, Edinburgh EH9 3FD, United Kingdom}
\newcommand{\FNAL}{Fermi National Accelerator Laboratory, Batavia, IL 60510, USA}
\newcommand{\Florida}{University of Florida, Gainesville, FL 32611, USA}
\newcommand{\GSSI}{INFN GSSI, L'Aquila, Italy}
\newcommand{\Genova}{INFN Sezione di Genova and University, Genova, Italy}
\newcommand{\GeorgiaTech}{Georgia Institute of Technology, Atlanta, GA 30332, USA}
\newcommand{\Granada}{Universidad de Granada, Granada E-18071, Spain}
\newcommand{\Hanyang}{Hanyang University, 222, Wangsimni-ro, Seongdong-gu, Seoul, 04763, Korea}
\newcommand{\Holyoke}{Mount Holyoke College, South Hadley, MA 01075, USA}
\newcommand{\Houston}{University of Houston, Houston, TX 77204, USA}
\newcommand{\IIS}{Indian Institute of Science, Centre for High Energy Physics, Bangalore 560012, India}
\newcommand{\IIT}{Illinois Institute of Technology, Chicago, IL 60616, USA}
\newcommand{\Imperial}{Imperial College London, London SW7 2AZ, United Kingdom}
\newcommand{\Kansas}{University of Kansas, Lawrence, KS 66045, USA}
\newcommand{\LANL}{Los Alamos National Laboratory, Los Alamos, NM 87545, USA}
\newcommand{\LNGS}{INFN LNGS, Assergi, Italy}
\newcommand{\LNS}{INFN LNS, Catania, Italy}
\newcommand{\LSU}{Louisiana State University, Baton Rouge, LA 70803, USA}
\newcommand{\Lancaster}{Lancaster University, Lancaster LA1 4YW, United Kingdom}
\newcommand{\Liverpool}{University of Liverpool, Liverpool L69 7ZE, United Kingdom}
\newcommand{\Manchester}{University of Manchester, Manchester M13 9PL, United Kingdom}
\newcommand{\Michigan}{University of Michigan, Ann Arbor, MI 48109, USA}
\newcommand{\Milano}{INFN Sezione di Milano, Milano, Italy}
\newcommand{\MilanoBicocca}{INFN Sezione di Milano Bicocca, Milano, Italy}
\newcommand{\Minnesota}{University of Minnesota, Minneapolis, MN 55455, USA}
\newcommand{\Napoli}{INFN Sezione di Napoli, Napoli, Italy}
\newcommand{\NotreDame}{University of Notre Dame, Notre Dame, IN 46556, USA}
\newcommand{\Oxford}{University of Oxford, Oxford OX1 3RH, United Kingdom}
\newcommand{\Padova}{INFN Sezione di Padova and University, Padova, Italy}
\newcommand{\Palermo}{Universit{\`a} degli Studi di Palermo, Palermo I-90123, Italy}
\newcommand{\Pavia}{INFN Sezione di Pavia and University, Pavia, Italy}
\newcommand{\Penn}{University of Pennsylvania, Philadelphia, PA 19104, USA}
\newcommand{\Pisa}{INFN Sezione di Pisa, Pisa, Italy}
\newcommand{\Pittsburgh}{University of Pittsburgh, Pittsburgh, PA 15260, USA}
\newcommand{\QueenMary}{Queen Mary University of London, London E1 4NS, United Kingdom}
\newcommand{\Rochester}{University of Rochester, Rochester, NY 14627, USA}
\newcommand{\Rutgers}{Rutgers University, Piscataway, NJ 08854, USA}
\newcommand{\SLAC}{SLAC National Accelerator Laboratory, Menlo Park, CA 94025, USA}
\newcommand{\SMU}{Southern Methodist University, Dallas, TX 75275, USA}
\newcommand{\SaoJose}{Instituto Tecnol{\'o}gico de Aeron{\'a}utica S{\~a}o Jos{\'e} dos Campos, SP 12228-900, Brazil}
\newcommand{\Sheffield}{University of Sheffield, School of Mathematical and Physical Sciences, Sheffield S3 7RH, United Kingdom}
\newcommand{\Sussex}{University of Sussex, Brighton BN1 9RH, United Kingdom}
\newcommand{\Syracuse}{Syracuse University, Syracuse, NY 13244, USA}
\newcommand{\TAMU}{Texas A{\&}M University, College Station, TX 77843, USA}
\newcommand{\Tufts}{Tufts University, Medford, MA 02155, USA}
\newcommand{\UCSB}{University of California Santa Barbara, Santa Barbara, CA 93106, USA}
\newcommand{\UTA}{University of Texas at Arlington, Arlington, TX 76019, USA}
\newcommand{\VirginiaTech}{Virginia Tech, Center for Neutrino Physics, Blacksburg, VA 24060, USA}
\newcommand{\Warwick}{University of Warwick, Coventry CV4 7AL, United Kingdom}
\newcommand{\York}{York University, Toronto, ON M3J 1P3, Canada}
\affiliation{\ABC}
\affiliation{\ANL}
\affiliation{\Alfenas}
\affiliation{\BNL}
\affiliation{\Bern}
\affiliation{\Bologna}
\affiliation{\CBPF}
\affiliation{\CERN}
\affiliation{\CIEMAT}
\affiliation{\CINVESTAV}
\affiliation{\CSU}
\affiliation{\CTI}
\affiliation{\Campinas}
\affiliation{\Catania}
\affiliation{\Chicago}
\affiliation{\Columbia}
\affiliation{\Edinburgh}
\affiliation{\FNAL}
\affiliation{\Florida}
\affiliation{\GSSI}
\affiliation{\Genova}
\affiliation{\GeorgiaTech}
\affiliation{\Granada}
\affiliation{\Hanyang}
\affiliation{\Holyoke}
\affiliation{\Houston}
\affiliation{\IIS}
\affiliation{\IIT}
\affiliation{\Imperial}
\affiliation{\Kansas}
\affiliation{\LANL}
\affiliation{\LNGS}
\affiliation{\LNS}
\affiliation{\LSU}
\affiliation{\Lancaster}
\affiliation{\Liverpool}
\affiliation{\Manchester}
\affiliation{\Michigan}
\affiliation{\Milano}
\affiliation{\MilanoBicocca}
\affiliation{\Minnesota}
\affiliation{\Napoli}
\affiliation{\NotreDame}
\affiliation{\Oxford}
\affiliation{\Padova}
\affiliation{\Palermo}
\affiliation{\Pavia}
\affiliation{\Penn}
\affiliation{\Pisa}
\affiliation{\Pittsburgh}
\affiliation{\QueenMary}
\affiliation{\Rochester}
\affiliation{\Rutgers}
\affiliation{\SLAC}
\affiliation{\SMU}
\affiliation{\SaoJose}
\affiliation{\Sheffield}
\affiliation{\Sussex}
\affiliation{\Syracuse}
\affiliation{\TAMU}
\affiliation{\Tufts}
\affiliation{\UCSB}
\affiliation{\UTA}
\affiliation{\VirginiaTech}
\affiliation{\Warwick}
\affiliation{\York}

\author{F.~Abd~Alrahman} \affiliation{\Houston}
\author{P.~Abratenko} \affiliation{\Tufts}
\author{N.~Abrego-Martinez} \affiliation{\CINVESTAV}
\author{F.~Akbar} \affiliation{\Rochester}
\author{L.~Aliaga-Soplin} \affiliation{\UTA}
\author{D.~Andrade~Aldana} \affiliation{\IIT}
\author{C.~Andreopoulos} \affiliation{\Liverpool}
\author{A.~Antonakis} \affiliation{\UCSB}
\author{M.~Artero~Pons} \affiliation{\Padova}
\author{J.~Asaadi} \affiliation{\UTA}
% ...

\collaboration{ICARUS and SBND collaborations for the SBN program}

\date{\today}%

\begin{abstract}
The Short-Baseline Neutrino Program has a broad physics reach across oscillation searches, cross-section measurements, and beyond Standard Model physics searches, all of which critically rely on the modeling of GeV-scale neutrino-argon interactions. This paper details the baseline set of systematic uncertainties on the interaction models used for such analyses. We include a particular focus on charged-current interactions without final-state pions, and on characteristics of the interaction model that are important for enabling searches for short-baseline neutrino oscillations. This work details new developments for describing the systematic uncertainties relevant for neutrino-argon interactions, especially for quasi-elastic interactions, as well as those driven by meson-exchange currents. These new developments are also relevant for other experiments, including DUNE.

\end{abstract}

\maketitle

{\renewcommand{\thefootnote}{}%
 \footnotetext{Correspondence: \href{mailto:info@sbn-pub.org}{info@sbn-pub.org}}%
 \addtocounter{footnote}{-1}}

\section{Introduction}
\label{sec:Introduction}
The Short-Baseline Neutrino (SBN) Program~\cite{SBNProposal, SBNProgram} consists of the SBND~\cite{sbndcollaboration2026shortbaselineneardetectorsbnd} and ICARUS~\cite{icaruscollaboration2023icarusfermilabshortbaselineneutrino} liquid argon time projection chamber (LArTPC) neutrino detectors placed along the Booster Neutrino Beam (BNB) at the Fermi National Accelerator Laboratory (FNAL)~\cite{MiniBooNE:2008hfu}. The physics aims of the SBN Program are to search for oscillations induced by eV-scale sterile neutrinos~\cite{Abazajian:2012ys}, search for new physics at the intensity frontier~\cite{Batell:2019nwo, Berger:2024xqk, Kelly:2020dda, deNiverville:2016rqh, Batell:2023mdn, Dutta:2021cip, Abdullahi:2023ejc}, and perform detailed studies of GeV-scale neutrino-argon interactions~\cite{Balantekin:2022jrq}. Each of these physics goals relies on the modeling of neutrino-argon interactions. This modeling, alongside that of the neutrino flux, underlies the predictions of the relative rates of neutrino interactions at the different detectors in the oscillation search. It will also be used in other measurements across the SBN Program's physics program. These include neutrino background rate predictions in searches for beyond Standard Model particles, as well as signal efficiency and background modeling in neutrino cross section measurements.

At the GeV scale, neutrino-argon interactions are governed by multiple competing modes that combine to produce the overall cross section~\cite{LlewellynSmith, Smith:1972xh, Formaggio:2012cpf, Pandey:2025vpa, NuSTEC:2017hzk}. Neutrinos can scatter off individual nucleons or quasi-bound states consisting of two or more nucleons. These multi-nucleon correlations are partially described by meson-exchange currents and also receive a contribution from short-range correlations that arise at high initial nucleon momentum~\cite{PhysRevC.83.045501, Martini:2009uj, Megias:2016ccm}. At low hadronic mass ($W \sim\,$\SI{1}{\giga\electronvolt}), the neutrino either elastically scatters off the nucleon ($\nu N \rightarrow \nu N$, in the neutral-current case), or exchanges its charge with the nucleon ($\nu_{\mu} n \rightarrow \mu^{-} p$, for charged-current) in a ``quasi-elastic'' scatter~\cite{LlewellynSmith, Smith:1972xh, Nieves:2004wx}. At higher momentum transfer (1.2$\,\lesssim W \lesssim\,$\SI{1.4}{\giga\electronvolt}), the neutrino can drive the nucleon into an excited resonant state (predominantly the $\Delta(1232)$, although higher resonances are also important), which then decays inside the nucleus~\cite{Rein:1980wg, PhysRevD.76.113004,PhysRevD.79.079903, Hernandez:2007qq}. Finally, at the highest momentum transfers accessible in the BNB ($W\gtrsim\,$\SI{1.4}{\giga\electronvolt}), the neutrino begins to access the quark nature of the nucleon, and shallow-/deep-inelastic scattering (SIS/DIS) interactions begin to become important~\cite{Bodek:2002vp, GRV98}. Shallow-inelastic scattering refers to the interface between resonance-dominated and quark-dominated degrees of freedom, whereas deep-inelastic scattering is reserved for interactions where quark degrees of freedom are directly relevant.
Each of these scattering modes is complicated by final-state interactions (FSI) of the outgoing hadrons as they exit the argon nucleus.

The SBN Program incorporates neutrino interaction models through its Monte Carlo simulation, which relies on a generator of neutrino-argon interactions. This event generator compiles a set of models for each of the interaction modes, and also connects them to a separate model for the simulation of final-state interactions of the outgoing hadrons. The GENIE neutrino event generator~\cite{Andreopoulos:2009rq, GENIE:2021zuu, GENIE:2021npt} in its \texttt{AR23\_20i\_00\_000} (\AR{23}) configuration is used for the initial SBN analyses~\cite{ICARUS:2026lvh, ICARUS:2024oqb}.

GENIE organizes the different interaction types into a series of modes that combine to build up the total cross section. The quasi-elastic (QE) mode covers the case where the neutrino interacts with a single nucleon~\cite{Bradford:2006yz, PhysRevD.88.113007, GENIE:2021zuu}. The meson-exchange current (MEC) mode covers the case where the neutrino interacts with a pair of nucleons~\cite{Dolan:2019susav2}. It neglects higher nucleon groupings, as well as a struck nucleon pair with a resonance. The resonant (RES) mode covers the case where a single nucleon is driven into a resonant state. Deep-inelastic scattering (DIS) covers the resonance-quark interface regime and the quark-neutrino scattering regime~\cite{Yang:2009zx}. Finally, the predominant modes are also complemented by other interaction types (all at the sub-percent level) such as coherent pion production (COH)~\cite{PhysRevD.79.053003}, as well as neutrino scattering directly off the atomic electrons around the argon nucleus.

\begin{figure}[t]
\centering
\includegraphics[width=0.95\linewidth]{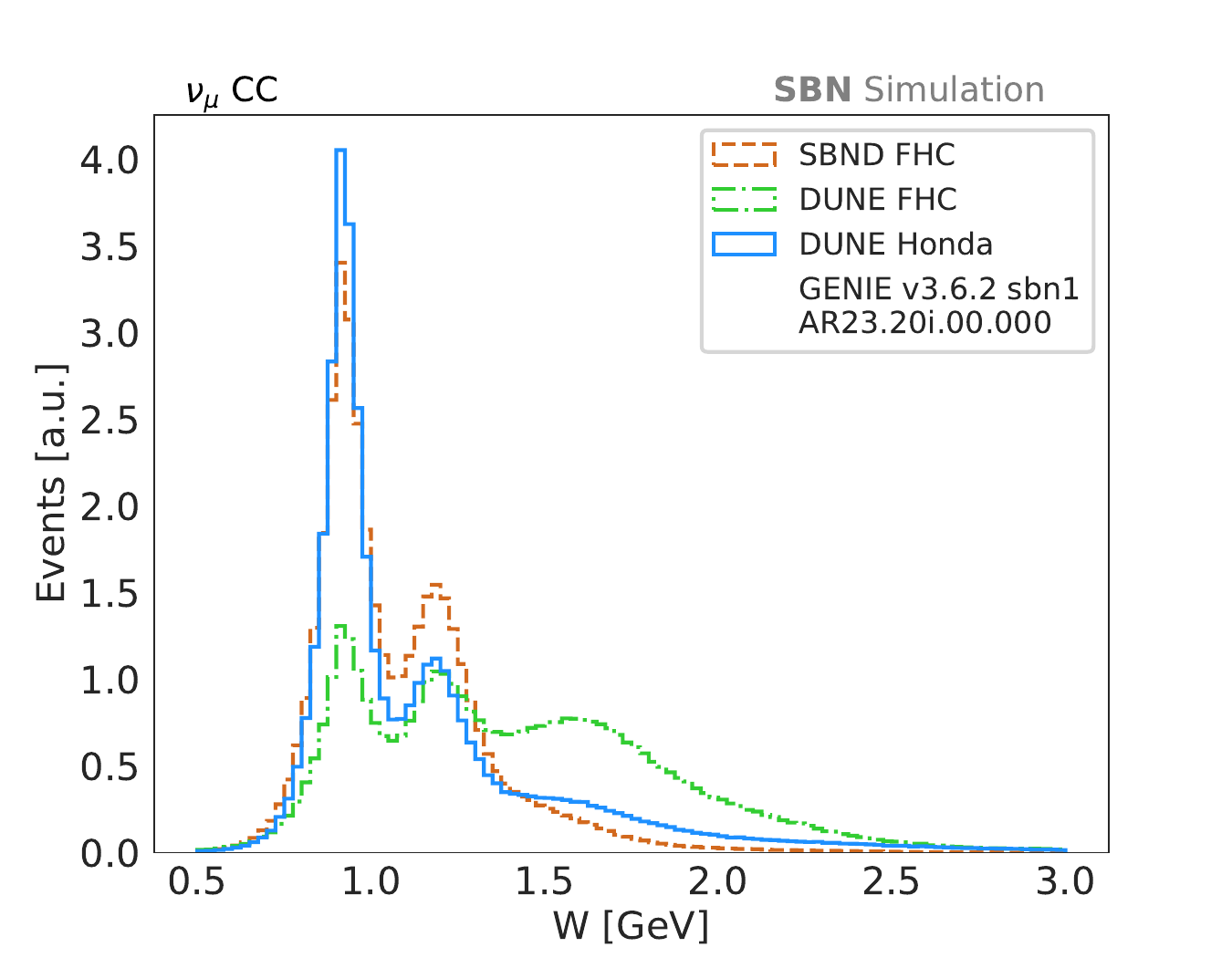}
\caption{Overlap of the SBN and DUNE kinematic phase space in terms of the hadronic invariant mass ($W$) in $\nu_{\mu}$-$^{40}$Ar interactions. The comparison between the SBND and DUNE neutrino-mode forward horn current (FHC)~\cite{DUNE:2020ypp, DUNE:SimConfigs}, as well as the Honda atmospheric neutrino flux~\cite{Honda_2015_atmospheric_flux}, is presented.
The quasi-elastic peak at $W \approx$ 1\,GeV, which dominates the event rate in the SBN Program and is the focus of this paper, accounts for roughly a third of the DUNE FHC interactions. Note that this one-dimensional projection does not fully characterize the shared phase space: at fixed $W$, the higher-energy DUNE flux populates a different range of $Q^{2}$ (and of other kinematic variables) than the BNB.
}
\label{overlap_numu_w}
\end{figure}

In this paper, we detail a tailored approach to uncertainty estimation for the \AR{23} model. Individual analyses will apply and extend this model as needed, and future development will complement the set of uncertainties implemented here. We focus on the modeling of charged-current neutrino interactions with pion-less final states, which drives much of the early physics measurements in the SBN Program, and in particular its first oscillation measurements.
This focus puts an emphasis on the QE mode, which governs much of the relevant rate.
MEC interactions are also important, especially for multi-proton final states.
Finally, RES (and, to a lesser extent, SIS/DIS) interactions can also be relevant for cases where the outgoing pion is absorbed by the argon nucleus through its FSI, or final state particles otherwise escape detection.
The paper compiles a large set of systematic uncertainties developed by the community over time to understand neutrino-nucleus interactions~\cite{ICARUS:2026lvh, MicroBooNE:2021ccs, GENIE:2021zuu}.
It also includes a significant amount of original development to incorporate effects important for the SBN Program within the scope of this work.
These new developments can also be incorporated by other experiments, such as the Deep Underground Neutrino Experiment (DUNE)~\cite{DUNE:2020ypp}, that rely on the same neutrino-argon interaction physics.
A quantitative demonstration of the overlap between the SBN Program and DUNE neutrino interactions is shown in Fig.~\ref{overlap_numu_w}, which compares the distribution of the hadronic invariant mass $W$ in $\nu_{\mu}$ charged-current interactions using the SBND and DUNE neutrino-mode forward horn current (FHC) neutrino fluxes, as well as the Honda atmospheric neutrino flux~\cite{Honda_2015_atmospheric_flux}.

Across the development of this paper, we have made a conscious effort not to tune our uncertainties to external neutrino-nucleus cross section measurements where possible. The design of the SBN Program oscillation search enables the two detectors to jointly constrain the cross section and obviates the need to incorporate external constraints from other experiments. This is especially important because many of those experiments would be impacted by the same short-baseline neutrino oscillations we are searching for in the SBN Program. The neutrino interaction model detailed here thus represents a largely theory-driven set of systematic uncertainties.

Due to the choice of this theory-driven set, the results of this work do not represent the best possible estimate of the uncertainty on neutrino-argon cross sections; such an estimation would rely on the previous measurements we exclude from this work. Rather, the results should be understood as a well-motivated set of baseline variations of the neutrino-argon cross section which can be expanded or adapted to the specific use cases of different SBN analyses. These variations are determined by extending previous development on neutrino-nucleus interaction uncertainties and incorporating input from theory predictions and model spreads wherever possible.

The design of the SBN Program oscillation search also puts a particular focus on certain relevant uncertainties in neutrino interactions. At minimum, the interaction model must be flexible enough to fit the event rate observed in the near detector. In addition, the near and far detectors in the SBN Program are not identical since they have different volumes, wire orientations, and other operating characteristics. These differences, alongside small differences in the neutrino flux, can cause the event samples in the near and far detectors to be subtly different, necessitating a reliance on neutrino interaction modeling (with an appropriate uncertainty) to have the flexibility to cover any differences. Furthermore, the detectors do not have a direct handle on the map between the reconstructed neutrino energy and the true neutrino energy, which determines any oscillation effect. Thus, assessing the uncertainty on this mapping is important. Finally, LArTPC neutrino detectors have an unprecedented ability to resolve the hadronic final states of neutrino interactions. In order to leverage this ability in measurements, the interaction model must accurately encapsulate the possible variations in the hadronic final state across each of the features detailed above. In this paper, we characterize the uncertainty model with metrics relevant for these needs. We show the uncertainties across multiple exclusive final states in terms of the variables relevant for oscillation searches, such as transverse momentum and the true neutrino energy resolution.

This work represents the starting point of neutrino-argon interaction modeling in the SBN Program. Individual analyses within the SBN Program will determine how to leverage this work to assess the interaction systematic uncertainty in each measurement. Furthermore, future work will expand the scope of the features considered by the SBN neutrino interaction model in order to expand the space of possible measurements that the program can perform.

The paper is organized as follows. The base interaction model around which the systematic uncertainty is assessed is introduced in Sec.~\ref{sec:Ar23}. Uncertainties on quasi-elastic interactions are detailed in Sec.~\ref{sec:QE}. The additional uncertainty from the interference between one-particle and two-particle currents is specified in Sec.~\ref{sec:Interference}. Section~\ref{sec:MEC} concerns systematic uncertainties associated with meson-exchange currents, and Sec.~\ref{sec:FSI} concerns final-state interaction uncertainties. The impact of the systematic uncertainty model, combining the new developments here with previous work, is shown in Sec.~\ref{sec:SBNReults}. Then, Sec.~\ref{sec:Benchmarks} benchmarks this systematic model against available cross section measurements external to the SBN Program. Finally, Sec.~\ref{sec:Conclusion} concludes the paper.

\section{Base Interaction Model}
\label{sec:Ar23}
The base interaction model refers to the nominal description of neutrino-argon scattering used to generate simulated events, prior to the application of any systematic variation, including corrections to the central value.
The SBN Program uses the GENIE comprehensive model configuration (CMC) \AR{23} as the base interaction model, which expands the available phase space coverage to maximize model flexibility while maintaining a robust underlying physics description.
Crucially, this broad phase space coverage provides the necessary foundation for the systematic model to reweight to different physics models and theoretical treatments.
In this section, the key modeling choices in each interaction mode are described.

In a CCQE interaction, the incoming neutrino exchanges its charge with a single bound nucleon.
\AR{23} computes the nuclear electroweak response using the Valencia model~\cite{Nieves:2004wx}, which evaluates the elementary $W$-nucleon vertex for a nucleon in a local Fermi gas (LFG) model~\cite{Valencia_CCinclusive}.
The requirement that the struck nucleon scatter into an unoccupied final state (Pauli blocking) restricts the allowed phase space.
The model evaluates the resulting particle-hole and $\Delta$-hole polarization propagator by resumming the long-range nucleon-nucleon correlations mediated by residual $\pi$- and $\rho$-meson exchange.
This resummation constitutes the random phase approximation (RPA)~\cite{Nieves:2004wx}, which suppresses the cross section at low four-momentum transfer due to a nuclear screening effect.
The vertex itself is governed by a set of vector and axial form factors, detailed further in Sec.~\ref{sec:AxialFormFactor}.
\AR{23} parameterizes the axial form factor using a $z$-expansion~\cite{meyer2025nucleonaxialformfactor} rather than the traditional dipole form.
The $z$-expansion is a polynomial expansion in the $z$ parameter and allows more kinematic flexibility than the dipole approach.
The model can be easily reweighted to alternative models, as described in Sec.~\ref{sec:AxialFormFactor}.

The nuclear ground state specifies the momentum and the binding energy of the struck nucleon in a neutrino-nucleus interaction.
For the nuclear ground state, \AR{23} uses a correlated LFG model.
In this approach, the target nucleus is modeled as an ensemble of bound nucleons.
Unlike a global Fermi gas model, the Fermi momentum, $p_F(r)$, is a function of the radial position, $r$.
The nucleon momentum is sampled from a bulk distribution up to $p_F(r)$, with the addition of a short-range correlation (SRC) tail extending out to higher momenta to account for high-momentum correlated pairs~\cite{LI2025139734}.
The fraction of nucleons that are in the SRC region is set to 12\%, which results in generating 5\% of events with removal energy below the $Q$-value (the mass difference between the initial and final nucleus). The removal energy is calculated as
\begin{equation}
    E_\mathrm{rmv} = Q + T_F - \left( \sqrt{p^2_N + M^2_N} - M_N \right),
\end{equation}
where $p_N$ and $M_N$ are the momentum and mass of the struck nucleon, respectively, and $Q$ is the $Q$-value.
$T_F$ is defined as $\sqrt{p_F(r)^2 + M^2_N} - M_N$.
This approach extends the treatment of the original GENIE Valencia model, which modeled the removal energy as a single value.
It enables
broader phase space coverage of the kinematics of the struck nucleon and introduces a physically consistent correlation with the nucleon momentum.

Beyond scattering off a single nucleon from the nucleus, the neutrino can also interact with a pair of nucleons via meson-exchange currents and eject both from the nucleus in a two-particle--two-hole (2p2h) final state.
\AR{23} describes this process with the SuSAv2~\cite{Gonzalez-Jimenez:2014eqa,Megias:2016ccm,RuizSimo:2016rtu,RuizSimo:2016ikw} model, a fully relativistic calculation built from a superscaling framework.
Superscaling assumes that the nuclear response, once scaled by an appropriate kinematic factor, is approximately universal across different scattering probes.
This allows the scaling function to be constrained directly from inclusive electron-nucleus scattering data and then combined with a relativistic mean-field description of the nucleus to predict the neutrino-induced 2p2h response.
SuSAv2 provides broader energy-momentum transfer coverage than the Valencia GENIE model~\cite{PhysRevC.83.045501,schwehr2017genieimplementationificvalencia,PhysRevD.88.113007}, which imposes an explicit cutoff on the momentum transfer, $q_3$, at $\SI{1.2}{\giga\electronvolt\per c}$ to ensure that the semi-relativistic approximation remains valid.

At higher energy transfers, the neutrino can excite the struck nucleon into a baryonic resonance state, which subsequently decays into pions or photons.
These RES interactions are modeled based on the Rein-Sehgal quark-resonance excitation framework~\cite{Rein:1980wg}, which treats each baryon resonance as an excitation of a three-quark system in the relativistic harmonic-oscillator quark model~\cite{PhysRevD.4.2844}.
Both the vector and axial transition form factors are parameterized functions and fit directly to data, following Ref.~\cite{PhysRevD.74.014009} and Ref.~\cite{kuzmin2006axialmassesquasielasticneutrino}, respectively.
The original Rein-Sehgal formalism assumes a massless final-state lepton; the Kuzmin-Lyubushkin-Naumov extension~\cite{doi:10.1142/S0217732304016172} modifies the leptonic-current helicity amplitudes to account for a massive final-state lepton, and the Berger-Sehgal model adds a further pion-pole contribution to the axial current which is absent in the massless limit~\cite{PhysRevD.76.113004,10.1063/1.3274164}.
In addition, neutrinos can scatter coherently off the entire $^{40}$Ar nucleus, producing a forward-going pion while leaving the target nucleus intact in its ground state.
These COH interactions are simulated using the Berger-Sehgal model with the lepton mass correction~\cite{PhysRevD.79.053003}.

At the highest energies accessible in the BNB, scattering occurs directly on quark constituents.
SIS and DIS interactions are modeled using the Bodek-Yang scaling model with GRV98 parton distribution functions~\cite{Bodek:2002vp, GRV98}.
Hadronization is simulated using the AGKY framework~\cite{Yang:2009zx, GENIE:2021zuu}.
At hadronic invariant mass ($W$) below \SI{2.3}{\giga\electronvolt\per c\squared}, an empirical KNO scaling-based phenomenological model~\cite{KOBA1972317} is used.
At $W >\,$\SI{3.0}{\giga\electronvolt\per c\squared}, PYTHIA6~\cite{sjostrand1992pythia} handles string fragmentation.
A linear transition is used between the two regions to ensure continuity.

\begin{figure*}[t]
    \centering
    \includegraphics[width=0.45\linewidth]{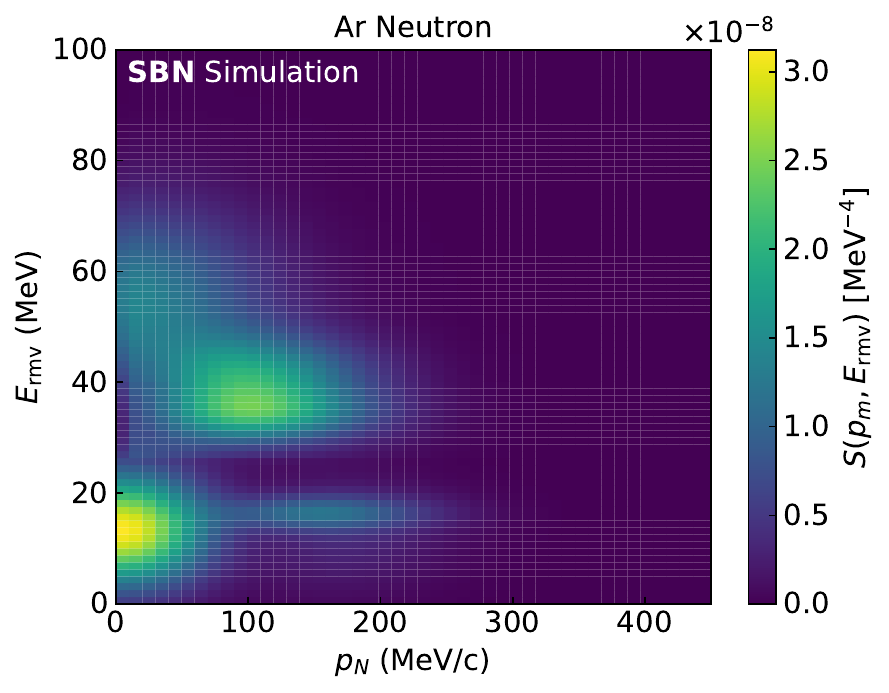}
    \includegraphics[width=0.435\linewidth]{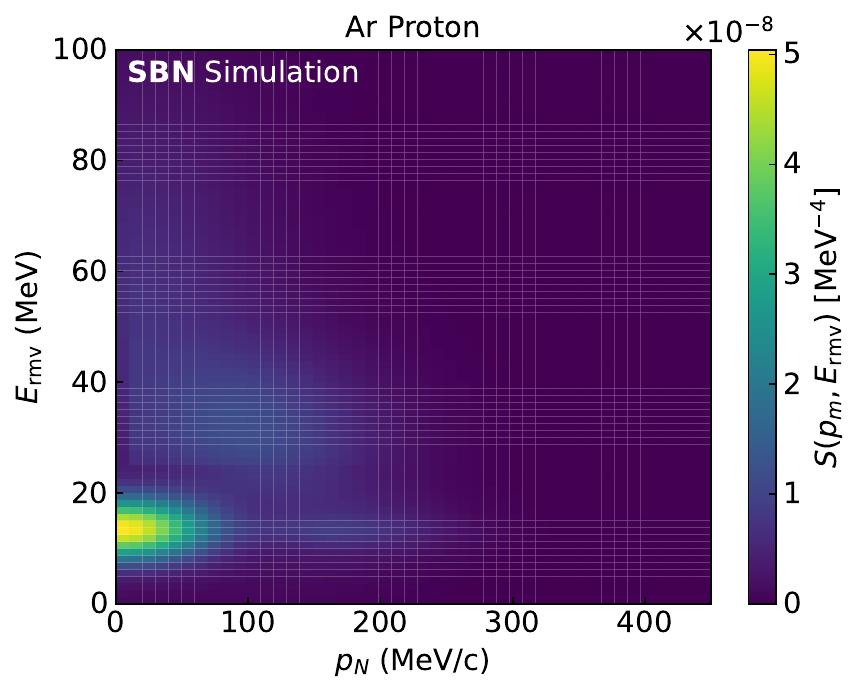}
    \caption{Spectral function for the $^{40}$Ar nucleus, shown as a two-dimensional distribution of the removal energy ($E_\mathrm{rmv}$), and the initial nucleon momentum ($p_N$) for neutrons (left) and protons (right).}
    \label{fig:argon_SF}
\end{figure*}

Finally, the FSI of the hadrons produced at the vertex are simulated in a single step of hadron-nucleus level scattering (``hA2018''~\cite{Dytman:2021ohr}).
Rather than simulating successive individual scatters inside the nucleus, hA2018 computes an effective probability for each type of final fate (e.g., charge exchange, inelastic, pion production, or absorption) as a function of incident hadron kinematics.

\section{Quasi-Elastic Uncertainties}
\label{sec:QE}
\subsection{Ground State}
\label{sec:GroundState}
In this work, we apply a model for the $^{40}$Ar ground state in quasi-elastic interactions with a spectral function (SF) based on electron scattering measurements. The $^{40}$Ar proton spectral function is built from $(e,e'p)$ data on $^{40}$Ar~\cite{JlabargonSF}. For neutrons, it is taken from $(e,e'p)$ data on titanium~\cite{JeffersonLabHallA:2022ljj}. Titanium has 22 protons, and so its proton spectral function acts as a proxy for the $^{40}$Ar neutron spectral function. The implementation follows that of Ref.~\cite{NoemiSF}. This new model is implemented as a GENIE CMC, \texttt{AR25\_20i\_00\_000} (\AR{25}), available in GENIE \lstinline{v3.8}. In this work, it is applied to develop systematic uncertainties for \AR{23}.
The spectral function is the joint probability distribution of the nucleon momentum ($p_N$) and removal energy ($E_\mathrm{rmv}$). For a nucleon with isospin $\tau \in \{p, n\}$ and momentum $\vec{k}$, the spectral function, $P_{\tau}(\vec{k}, E)$, can be written as
\begin{equation}
\begin{split}
    P_{\tau}(\vec{k}, E) & = \sum_n \left| \bra{0} \left[ \ket{\vec{k},\tau} \otimes \ket{\Psi^{A-1}_n} \right] \right|^2 \delta(E + E_0 - E^{A-1}_n) \\
    & = P^{\mathrm{MF}}_{\tau}(\vec{k}, E) + P^{\mathrm{corr}}_{\tau}(\vec{k}, E),
\end{split}
\end{equation}
where $\ket{k, \tau}$ is the plane-wave state of the nucleon ($\tau$), $\ket{0}$ is the ground state of the Hamiltonian with energy $E_0$, and $\ket{\Psi^{A-1}_N}$ and $E^{A-1}_N$ are the energy eigenstates and eigenvalues of the residual $A-1$ nucleus. The spectral function can be decomposed into a mean-field contribution ($P_{MF}$) and a correlation contribution ($P_{corr}$), and the latter term becomes dominant for nucleon momenta above the Fermi momentum. The momentum distribution of the initial nucleon, $n_{\tau}(\vec{k})$, is obtained by integrating the spectral function over the removal energy
\begin{equation}
    n_{\tau}(\vec{k}) = \int dE P_{\tau}(\vec{k}, E).
\end{equation}

Fig.~\ref{fig:argon_SF} shows the obtained spectral function for nucleons in the $^{40}$Ar nucleus, assuming the missing energy of the states follows a Gaussian distribution. The peaks of the distributions correspond to the shell-model orbitals. The contribution from $s$ and $p$ shells of the nucleus is visible in the low momentum and energy region. Notably, the $2s_{1/2}$ shell has a narrow peak in the removal energy distribution with population in both lower ($<$ \SI{100}{MeV/c}) and higher ($>$ \SI{100}{MeV/c}) initial nucleon momentum regions. With increasing $E_\mathrm{rmv}$, $1d_{3/2}$, $1d_{5/2}$, $1p_{1/2}$, $1p_{3/2}$, $1s_{1/2}$ shells show peaks. In particular, the $1s_{1/2}$ shell has a broad peak in high $E_\mathrm{rmv}$ and low $p_N$. The correlated component, computed from the approach of Ref.~\cite{SF_corr}, dominates at higher missing momentum.

In the \AR{25} implementation, a precomputed SF in grids of $(p_N, E_\mathrm{rmv})$ coordinates is used as the nuclear ground state model~\cite{GENIESF}. The initial nucleon momentum and removal energy are sampled from this table, and the direction of the nucleon is sampled isotropically, as in the LFG model. The high-momentum tail of the SF accounts for the ground state kinematics of nucleons in SRC pairs for single-nucleon CCQE events. Following the GENIE framework, multi-nucleon ejection processes are left to separate interaction modes.

\begin{figure}
    \centering
    \includegraphics[width=0.95\linewidth]{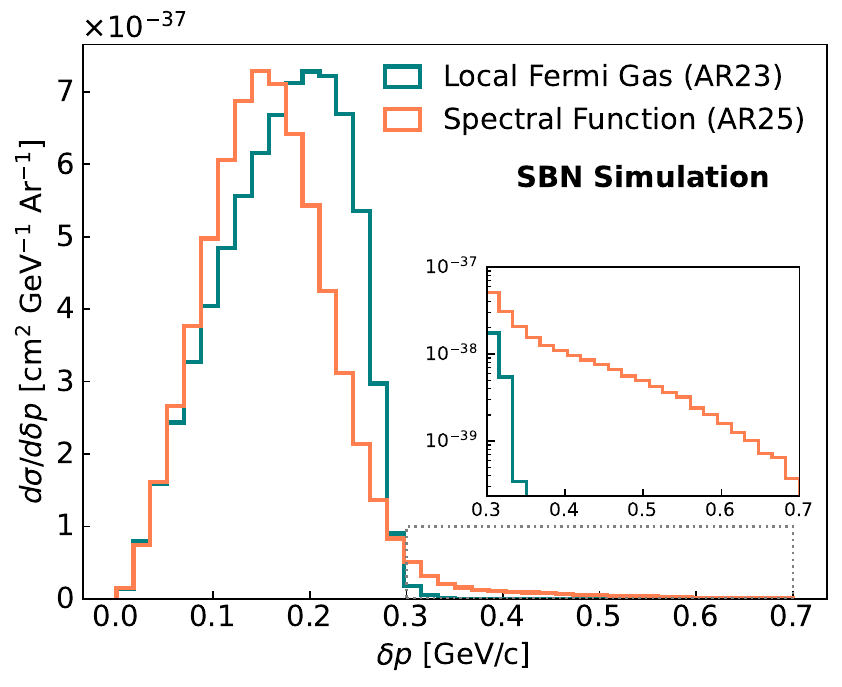}
    \caption{The momentum imbalance $\delta p$ calculated from outgoing muon and proton kinematics, from GENIE prediction of CCQE interactions using the LFG and SF nuclear models. As the FSI simulation is turned off for these samples, the distribution directly represents the nucleon initial state.}
    \label{fig:LFG_vs_SF-deltap}
\end{figure}

For CCQE interactions, the kinematic imbalance between final state particles is a useful proxy for nuclear effects, and is widely studied in accelerator neutrino experiments. For instance, the momentum imbalance between the final state lepton and nucleon can be calculated as
\begin{equation}
    \delta p = \sqrt{\delta p^2_T + \delta p^2_L },
\end{equation}
where the momentum projected into the plane transverse to the neutrino direction, $\delta p_T$, is calculated as
\begin{equation}
    \delta \vec{p}_T = \vec{p}^{\, \mu}_{T} + \vec{p}^{\, p}_{T}.
\end{equation}
The longitudinal momentum component along the neutrino direction, $\delta p_L$, is calculated as
\begin{equation}
    \delta p_L =  (p^{\, \mu}_z + p^{\, p}_z) - (T^{\, \mu} + T^{\, p} + B),
\end{equation}
where $\vec{p}^{\, \mu, \, p}_{T}$, $p^{\, \mu, \, p}_z$, and $T^{\, \mu, \, p}$ are the transverse momentum, longitudinal momentum, and kinetic energy of the candidate muon and proton, respectively, and $B$ is a fixed removal energy, for instance, \SI{30.9}{MeV} from \AR{23}~\cite{GKI}. In the absence of secondary nuclear effects, this variable serves as a proxy for the initial momentum of the struck nucleon. The $\delta p$ distributions for the LFG and SF models, where the FSI simulation is turned off, are shown in Fig.~\ref{fig:LFG_vs_SF-deltap}. The SF distribution shows the peak position shifted to lower momentum, with a correlated tail extending to higher momentum.

As the choice of nuclear ground-state model carries inherent theoretical uncertainties, we must evaluate the associated systematic uncertainties. We implement a model-variance uncertainty that interpolates between the predictions from different models, to quantify this baseline shift as an uncertainty. Because the interactions span a complex, multidimensional phase space, we implement these uncertainties through a reweighting procedure. In this procedure, an event in the nominal MC sample is given a weight calculated as the ratio of the differential cross section of the two relevant models, in the 3-dimensional phase space of choice. These ratios are precomputed and stored as 3-dimensional histograms, and the reweight for each event is obtained from the interpolation within the nearest surrounding bin edges.

We reweight in the kinematic variables of neutrino energy ($E_{\nu}$), energy transfer ($q_0$), and three-momentum transfer ($q_3$). The weight $w$ in a specific bin $i$ is calculated as:
\begin{equation}
    w_i\left(E_{\nu};q_{0};{q}_{3}\right) = \frac{\left(\frac{d^3 \sigma }{dE_{\nu}dq_{0}d{q}_{3}}\right)_{M_{alt}, i}}{\left(\frac{d^3 \sigma }{dE_{\nu}dq_{0}d{q}_{3}}\right)_{M_{nom}, i}},
\end{equation}
where $M_{alt}$ and $M_{nom}$ represent the alternate and nominal models.

These three variables fully characterize the leptonic part of the interaction. In the hadronic part, they neglect the initial momentum of the struck nucleon(s) and their binding energy. In the case of the reweight from \AR{23} to \AR{25} nuclear ground state models, the reweight systematic uncertainty accounts for the changes in energy and momentum transfer to the nucleus arising from the different initial nucleon energy and momentum, but neglects the direct impact of the initial kinematics themselves. This choice is made in part because the \AR{23} base model does not have the phase space coverage to correctly reweight those initial kinematics in any case (see Fig.~\ref{fig:LFG_vs_SF-deltap}), as well as to reduce the dimensionality of the reweight.

In addition, we split up the model reweight into separate systematic uncertainties binned by the energy transfer.
As will be discussed, this procedure is also followed for other model systematic reweights included in this work. The systematic uncertainty is parameterized as such because different models impact the cross section in different kinematic regions (for example, the effect of CRPA is most important at low energy transfer, $q_0$). Furthermore, from a practical perspective, this parameterization imbues the uncertainties with more possible variation in the shape of kinematic distributions.

\subsection{Removal Energy}
\label{sec:MissingEnergy}
To augment the ($E_\nu, q_0, q_3$) systematic reweight to the spectral function ground state (\AR{25}), we also include a shift uncertainty to the struck nucleon removal energy. Accounting for this effect is critical to properly assess systematic uncertainties on the neutrino energy resolution in the SBN LArTPC detectors. These detectors can reconstruct both the leptonic and hadronic parts of the final state, and can therefore use the calorimetric technique to reconstruct neutrino energy~\cite{Ankowski:2015jya}:
\begin{equation}
    \label{eq:Ecalo}
    E_\mathrm{calo} = E_\ell + \sum\limits_j^\mathrm{pions} E_j + \sum\limits_i^\mathrm{protons} \left( T_i + E_{\mathrm{rmv},i} \right)\,,
\end{equation}
where $E_\ell$ is the lepton energy, $E_j$ is the energy of the $j$-th pion, $T_i$ is the kinetic energy of the $i$-th proton (neutrons are typically unobserved), and $E_{\mathrm{rmv},i}$ is its removal energy (taken as a mean value of \SI{32.3}{\mega\electronvolt}~\cite{Bodek:2018lmc, Bodek:2020wbk}).

The template-based systematic uncertainty detailed in Sec.~\ref{sec:GroundState} does not directly account for variations in $E_\mathrm{rmv}$ motivated by the spectral function model. To account for this, we add a shift uncertainty on the removal energy. The shift uncertainty is defined as adjusting $E_\mathrm{rmv}$ by \SI{25}{\mega\electronvolt}$\times\sqrt{\text{\# struck nucleons}}$ for half of all neutrino interactions. The systematic is implemented by directly varying $E_\mathrm{calo}$ as in Eq.~\ref{eq:Ecalo}.

\begin{figure}[t]
    \centering
    \includegraphics[width=\linewidth]{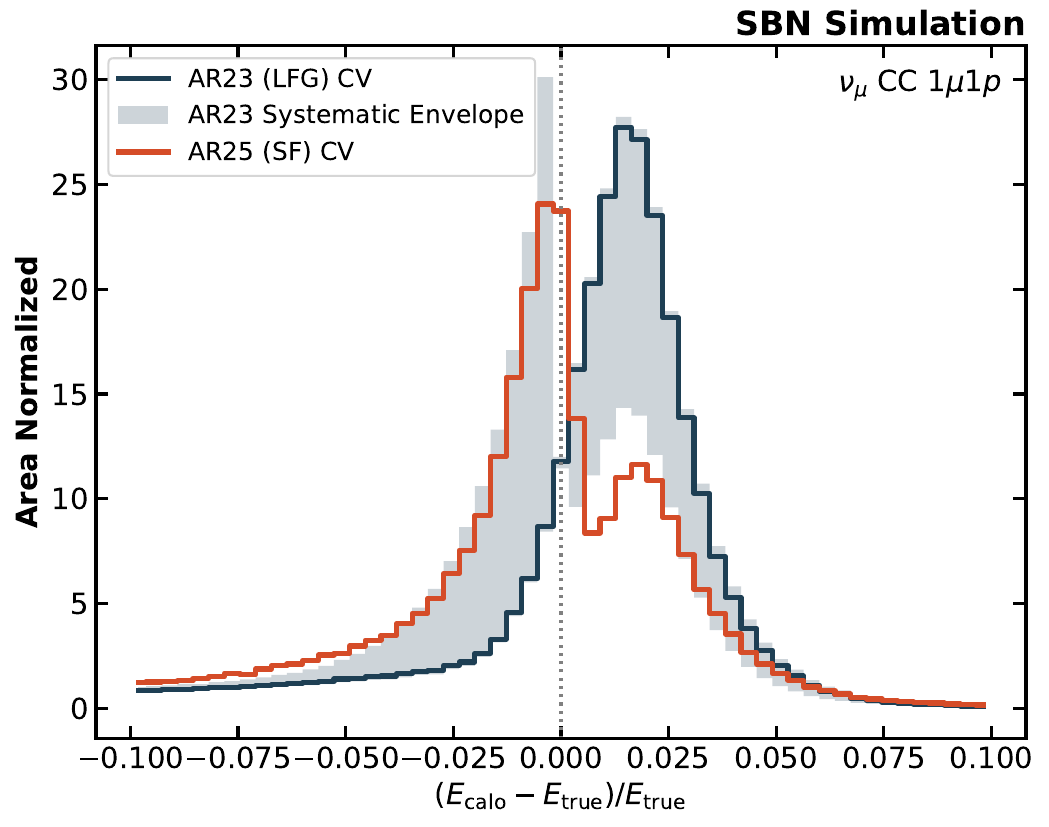}
    \caption{Comparison of the calorimetric neutrino energy resolution between the \lstinline{AR23} (LFG) and \lstinline{AR25} (SF) models, with the systematic envelope around \lstinline{AR23} included.}
    \label{fig:eres_overlay_1u1p}
\end{figure}

\begin{figure}[t]
    \centering
    \includegraphics[width=\linewidth]{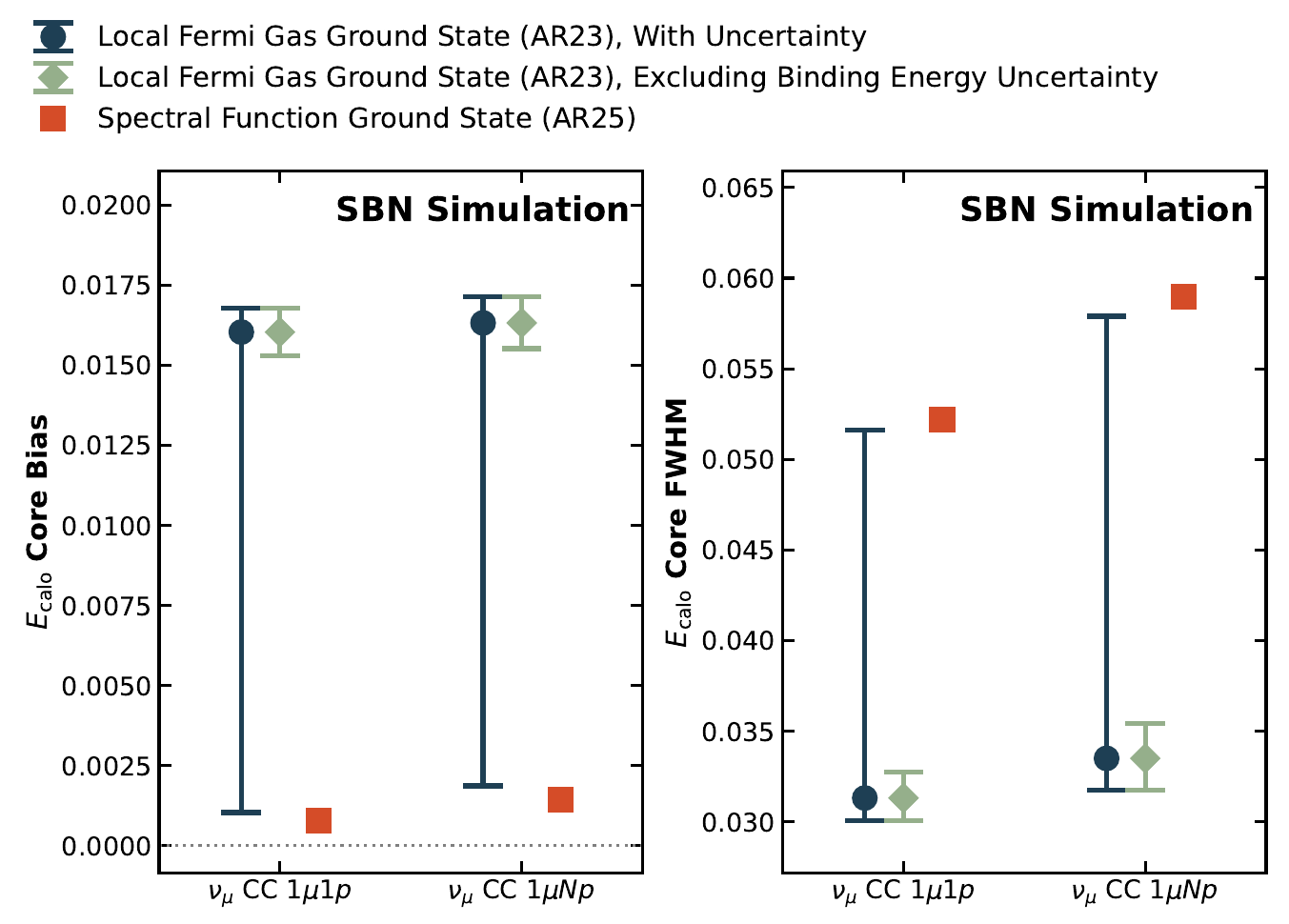}
    \caption{Comparison of core bias and full width at half maximum (FWHM) between the \lstinline{AR23} LFG and \lstinline{AR25} SF models. The uncertainty on the \lstinline{AR23} model is included, with and without the removal energy shift uncertainty.}
    \label{fig:Ermv_summary}
\end{figure}

\begin{figure*}[!ht]
    \centering
    \includegraphics[width=0.32\linewidth]{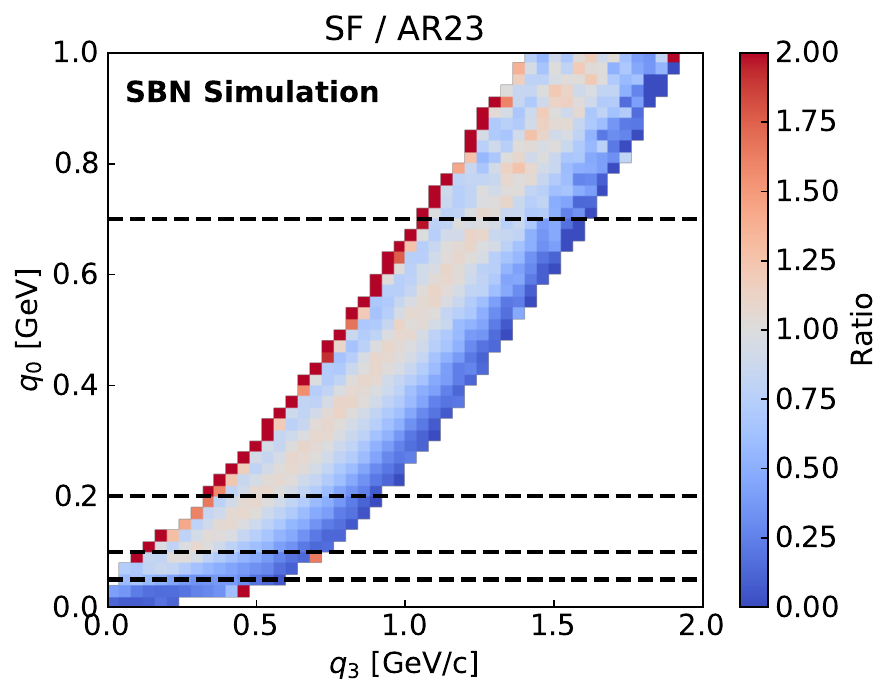}
    \includegraphics[width=0.32\linewidth]{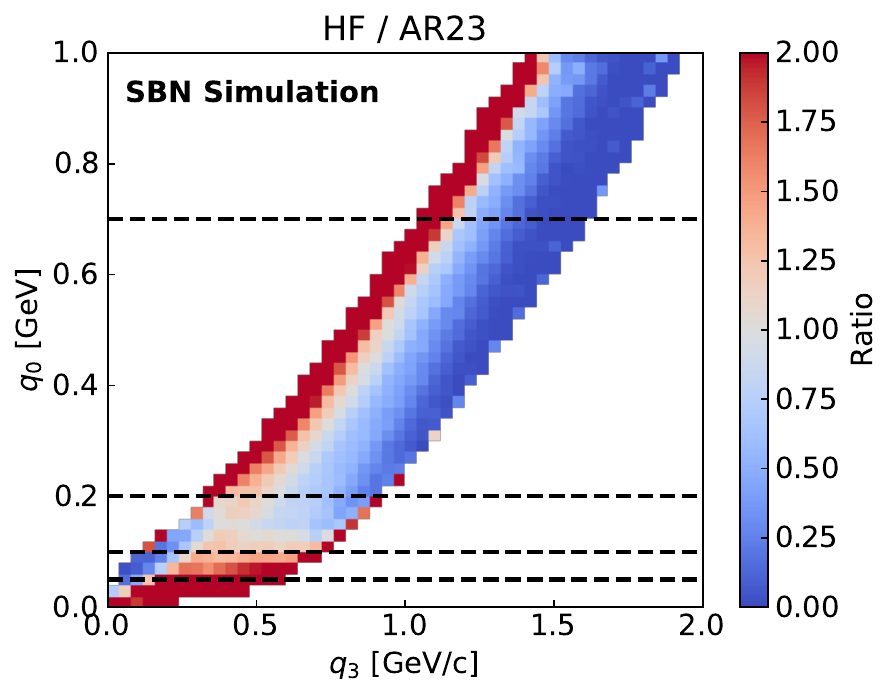}
    \includegraphics[width=0.32\linewidth]{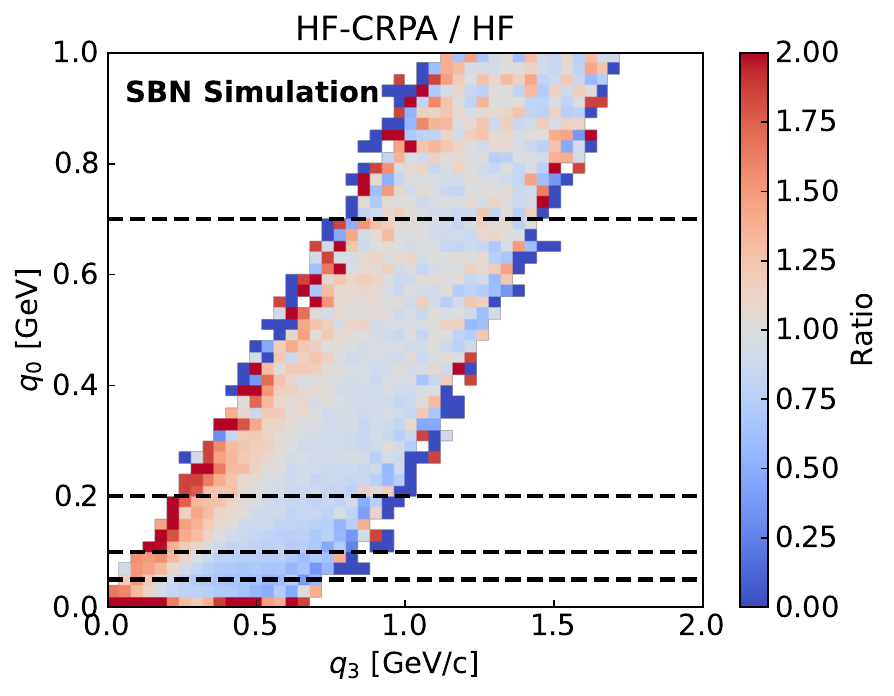}
    \caption{The ratio of the differential cross section in $(q_0, q_3)$ between different models: SF to \lstinline{AR23} (left), HF to \lstinline{AR23} (middle), and HF-CRPA to HF (right). The horizontal dotted lines indicate the boundaries for the $q_0$-dependent reweight bins.}
    \label{fig:q3q0_comparison_nuclear_models}
\end{figure*}

The impact of this shift can be quantified through the calorimetric neutrino energy resolution. This is shown in Fig.~\ref{fig:eres_overlay_1u1p} for $1\mu1p$ final states, which compares the resolution between the \AR{23} and \AR{25} models. The systematic envelope on \AR{23}, incorporating this shift uncertainty, is also shown. The shift uncertainty moves events from the low removal energy peak (the $d$ shells in the spectral function) to the high removal energy peak (the $p$ and $s$ shells), realistically capturing the variation between the LFG and SF models. Both distributions are fit to a Crystal Ball function plus a Gaussian to capture their core structure. The core bias (taken as the mean of the Crystal Ball function) and the full width at half maximum (FWHM, taken empirically from the combined fit) are shown in Fig.~\ref{fig:Ermv_summary}, separately for $1\mu1p$ and $1\mu Np$ (where $N\geq 1$) final states, counting protons above a kinetic energy threshold of $T_p > \SI{50}{\mega\electronvolt}$. Incorporating the shift uncertainty is critical to ensure coverage in the bias and resolution of neutrino energy reconstruction.

\subsection{Corrections to Factorization}
\label{sec:Factorization}
In the low-$Q^2$ region, the simple plane-wave impulse approximation (PWIA), used for all previously introduced models, introduces inaccuracies by neglecting nuclear responses. Therefore, incorporating effects beyond this framework becomes increasingly important. To account for this, GENIE provides a Hartree–Fock (HF) mean-field model with continuum random phase approximation (HF-CRPA) corrections to provide a more realistic description by treating the outgoing nucleon with a distorted wave function rather than a plane wave~\cite{Pandey:2014tza, GENIE:CRPA}. This approach has shown improved performance in describing electron scattering data~\cite{Pandey:2014tza, Pandey:2025vpa}.

We use these models to account for systematic uncertainties in the treatment of factorization breakdown at low energy transfer. One systematic uncertainty is the variation between the \AR{23} base model (which uses an RPA correction at low energy transfer) and the HF model. A second is the variation from HF to HF-CRPA. These are each implemented as a template reweight in the $(E_\nu, q_0, q_3)$ coordinates, binned in $q_0$ as described in Sec.~\ref{sec:GroundState}.

The template ratios (including also the SF template from Sec.~\ref{sec:GroundState}) in $(q_0, q_3)$, averaged over the SBN BNB flux, are shown in Fig.~\ref{fig:q3q0_comparison_nuclear_models}. Taken together, these systematic uncertainties construct a space of model variations that span possible treatments in quasi-elastic scattering across the ground state and factorization modeling. They allow for realistic variations in the quasi-elastic cross section that may be observed in SBN data.

\subsection{Axial Form Factor}
\label{sec:AxialFormFactor}
The differential scattering cross section for charged-current quasi-elastic interactions can be given in terms of the Mandelstam variables as

\begin{equation}
\begin{aligned}
\frac{d\sigma}{dq^2} = \frac{G_F^2M^2\cos^2\theta_C}{8\pi E^2_{\nu}} \Biggl[ & A(q^2) \mp B(q^2) \frac{(s-u)}{M^2} \\
& + C(q^2)\frac{(s-u)^2}{M^4} \Biggr]\,,
\end{aligned}
\end{equation}
where $A(q^2), B(q^2), C(q^2)$ can be parameterized in terms of two vector form factors, an axial vector form factor, and a pseudoscalar form factor~\cite{LlewellynSmith} and the sign before the $B(q^2)$ is negative (positive) in the case of neutrino (antineutrino) scattering. The partially conserved axial current (PCAC) relation relates the pseudoscalar form factor to the axial vector form factor, while the isovector vector form factors can be constrained by existing electron scattering data~\cite{Bradford:2006yz}. As a result, the least understood and dominant form factor uncertainty comes from the axial vector form factor.

As an alternative to the dipole parameterization of the axial form factor, the $z$-expansion offers less strict shape constraints \cite{meyer2025nucleonaxialformfactor}. The $z$-expansion maps the one-dimensional $t=-Q^2$ onto a unit circle bounded by $t_{cut} = 9m_{\pi}^2$ using the expansion parameter $z$ defined in Eq.~\ref{eqn:z}. A polynomial of order $k_{max}$ in this expansion parameter can be used to fit coefficients $a_{k}$ for $k=1, \ldots, k_{max}-4$ to existing data with the remaining coefficients determined by QCD sum rules \cite{PhysRevD.92.013013}. Thus, the axial form factor is given by
\begin{equation}\label{eqn:zexp}
F_A(Q^2) = \sum_{k=0}^{k_{max}} a_k z^k,\quad\quad F_A(0) = g_A\,,
\end{equation}
where $z$ is equal to
\begin{equation}\label{eqn:z}
z(Q^2, t_{cut}, t_0) = \frac{\sqrt{t_{cut}+Q^2} - \sqrt{t_{cut}-t_0}}{\sqrt{t_{cut}+Q^2}+\sqrt{t_{cut}-t_0}}\,,
\end{equation}
where $t_0$ is a free parameter to choose in the expansion, and the sum rules are
\begin{equation}
\left. \frac{d^n F_A(z)}{dz^n} \right|_{z=1} = 0, \quad n \in \{0, 1, 2, 3\}.
\end{equation}

\begin{figure}[t]
    \centering
    \includegraphics[width=\linewidth]{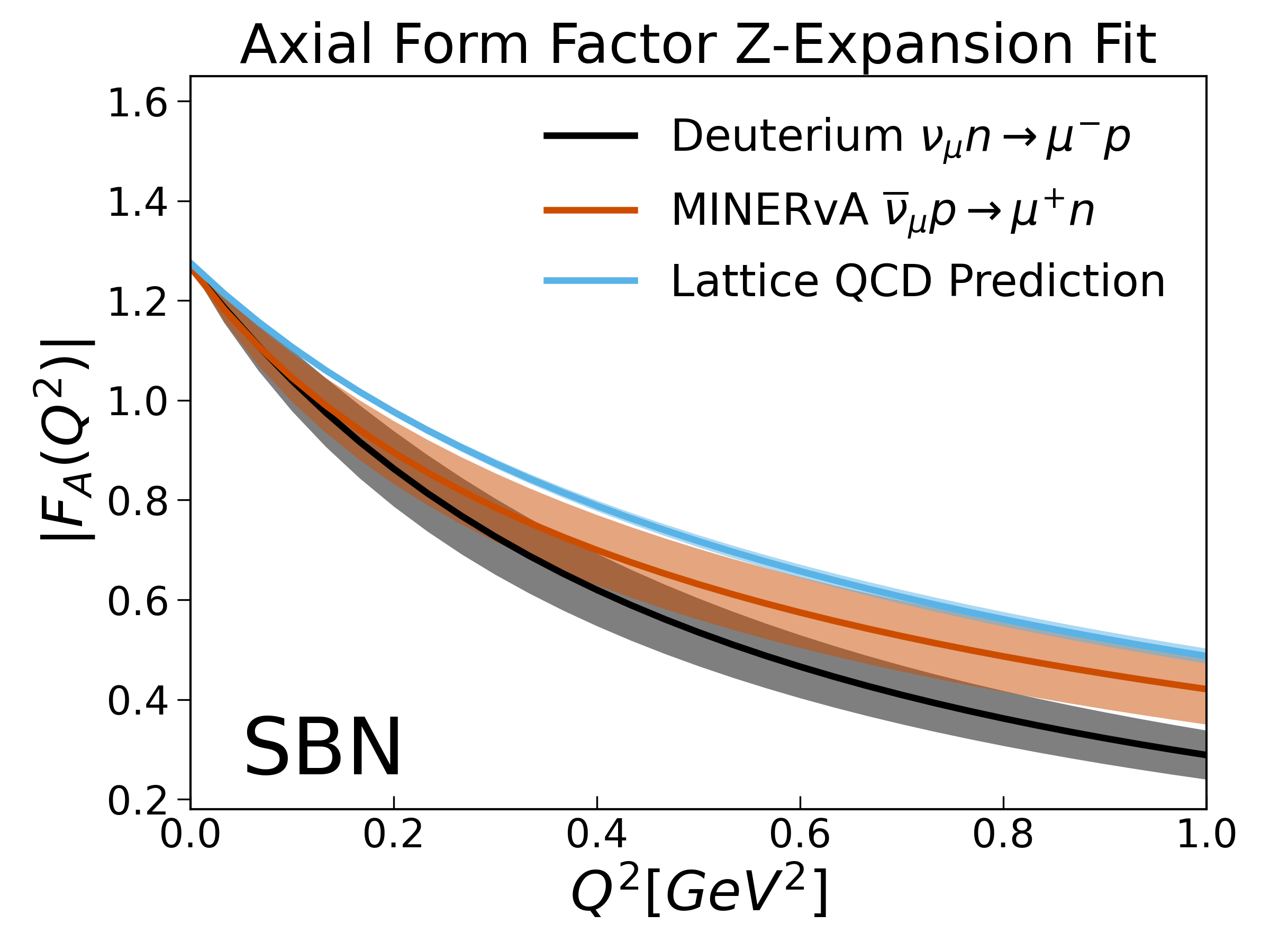}
    \caption{Comparison of referenced axial form factor results with uncertainties. Deuterium refers to the results from Ref.~\cite{PhysRevD.93.113015}, MINERvA refers to Ref.~\cite{MINERvA:2023avz}, and the lattice QCD prediction refers to Ref.~\cite{meyer2026nucleonaxialformfactor}. Although the uncertainty determined by Ref.~\cite{meyer2026nucleonaxialformfactor} is plotted here, we note that the spread between different lattice QCD predictions is larger than this assessed uncertainty~\cite{annurev:/content/journals/10.1146/annurev-nucl-010622-120608}.
    }
    \label{fig:axial}
\end{figure}

The choice of coefficient values in the $z$-expansion parameterization is an active area of research. Historically, event generators have adopted values from measurements on deuterium \cite{PhysRevD.93.113015} (as in the case of \AR{23}). These measurements utilize bubble chamber datasets from the early 1980s \cite{PhysRevD.26.537, PhysRevD.23.2499, PhysRevD.28.436}. These results, however, broadly differ from predictions made by lattice quantum chromodynamics (LQCD) \cite{annurev:/content/journals/10.1146/annurev-nucl-010622-120608}. Finally, a measurement from the MINERvA collaboration \cite{MINERvA:2023avz} offers an independent constraint on the form factor with a modern dataset. The three results are compared in Fig.~\ref{fig:axial}.

\begin{table*}[t]
\centering
\begin{tabular}{cccccc}
\hline
Model & $r_A^2$ [\si{\femto\meter\squared}] & $\Delta\chi^2(r_A^2)$ & $|F_A(\langle Q^2\rangle)|$ & $\Delta\chi^2(F_A(\langle Q^2\rangle))$ & $k_{max}$\\
\hline
Deuterium~\cite{PhysRevD.93.113015} & 0.46(22) & 0.08 & 0.592(71) & 1.47 & 8\\
LQCD~\cite{meyer2026nucleonaxialformfactor} & 0.36(3) & 0.46 & 0.766(11) & 1.54 & 6\\
MINERvA~\cite{MINERvA:2023avz} & 0.53(25) & -- & 0.678(71) & -- & 8\\
\end{tabular}
\caption{Comparison of the three axial form factor models. We show the inferred axial radius ($r_A^2$) values of each model. We also show two $\Delta\chi^2$ comparisons to validate the consistency of the deuterium and LQCD values with the MINERvA value and measured uncertainty through evaluations at the average value for the SBN Program: $\langle Q^2\rangle=\,$\SI{0.43}{GeV\squared}. Although we apply the uncertainty determined by Ref.~\cite{meyer2026nucleonaxialformfactor} here, we note that the spread between different lattice QCD predictions is larger than this assessed uncertainty~\cite{annurev:/content/journals/10.1146/annurev-nucl-010622-120608}.}
\label{table:axialFFComparison}
\end{table*}

For the SBN neutrino interaction central value and systematic uncertainty, we elect to directly use the results of the MINERvA measurement. The central value of this measurement falls between the values provided by lattice QCD predictions and the historical deuterium result. Its uncertainties also provide sufficient coverage of lattice QCD and deuterium results, which is crucial for allowing nuisance parameters to prefer alternative descriptions in the context of oscillation measurements.

Table~\ref{table:axialFFComparison} quantifies the agreement between the MINERvA measurement and the other two available axial form factor models. The uncertainty on the MINERvA measurement is large enough to cover the difference with the deuterium and lattice QCD results at both low and typical $Q^2$ values. In principle, the same short-baseline sterile neutrino oscillations that the SBN Program is searching for could have impacted the MINERvA experimental result. The agreement with lattice QCD results therefore serves as a critical cross-check with a fully theory-driven result.

When performing analyses, it is often desirable to account for non-Gaussian behavior in systematics by implementing a pull term in a $\chi^2$ governed by nuisance parameters and to perform fits to data. Uncorrelated nuisance parameters are typically the simplest and most practical to use in such contexts. Given the correlated nature of the $z$-expansion coefficients, a principal component analysis is applied to the covariance matrix on the $a_k$ parameters (see Eq.~\ref{eqn:zexp}). The eigenvectors of the covariance matrix can then be used to construct a set of uncorrelated nuisance parameters typically referred to as $b_k$.

\section{Uncertainty for Interference Effects in Quasi-Elastic Scattering}
\label{sec:Interference}
\begin{figure*}
    \centering
    \includegraphics[width=0.245\linewidth]{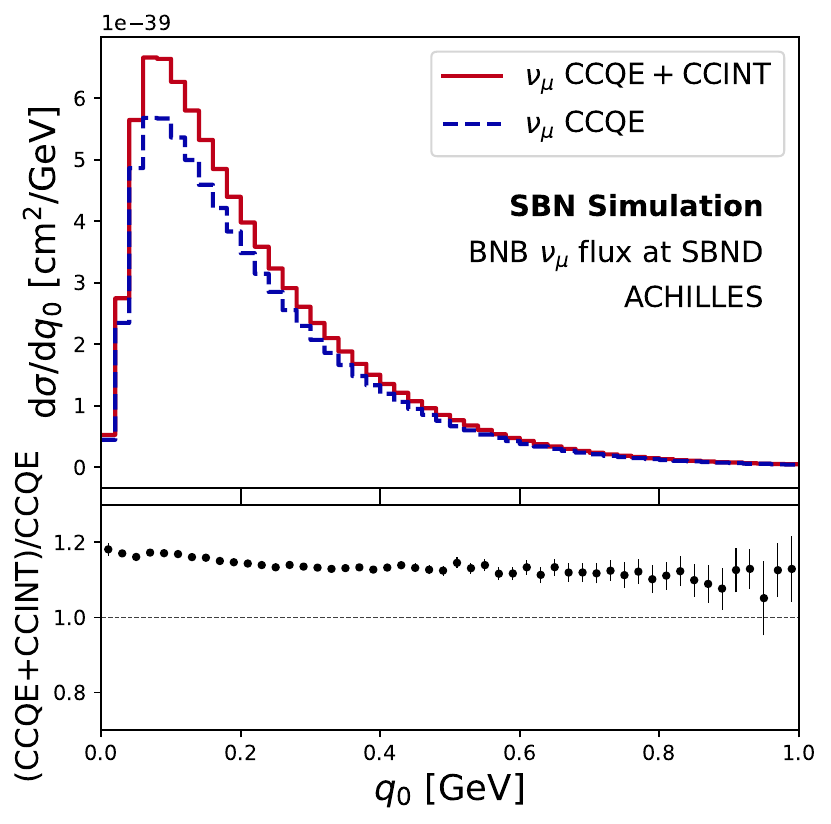}
    \includegraphics[width=0.245\linewidth]{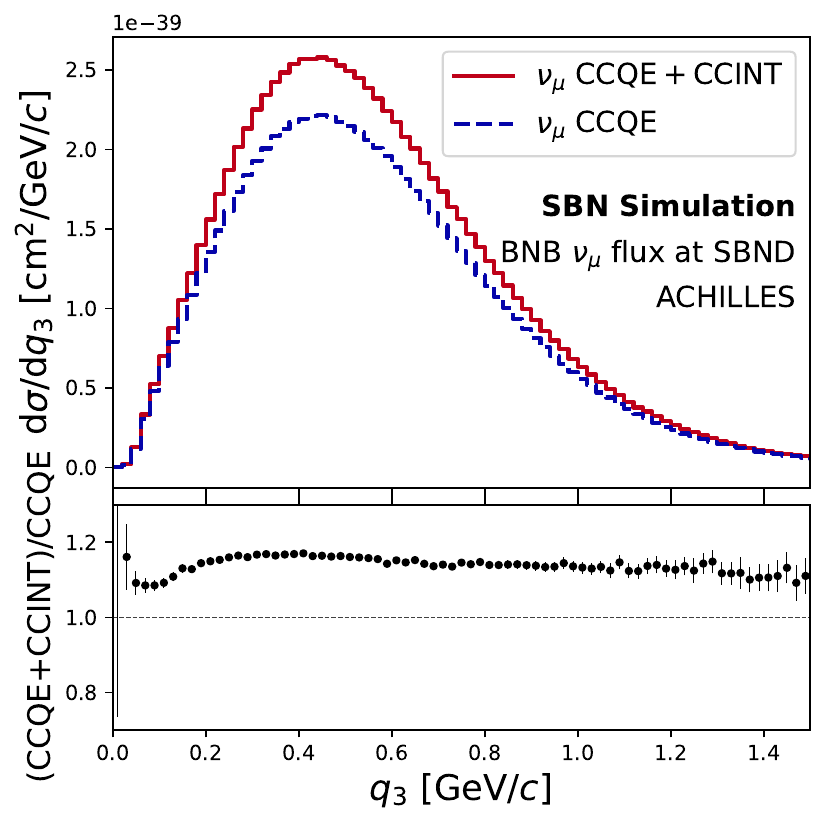}
    \includegraphics[width=0.245\linewidth]{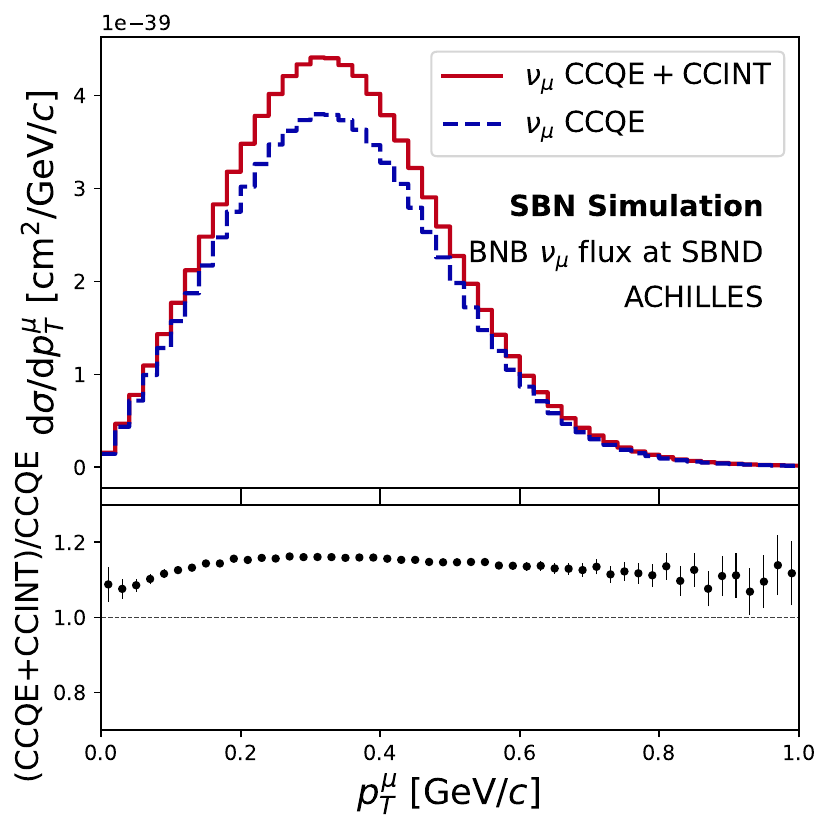}
    \includegraphics[width=0.245\linewidth]{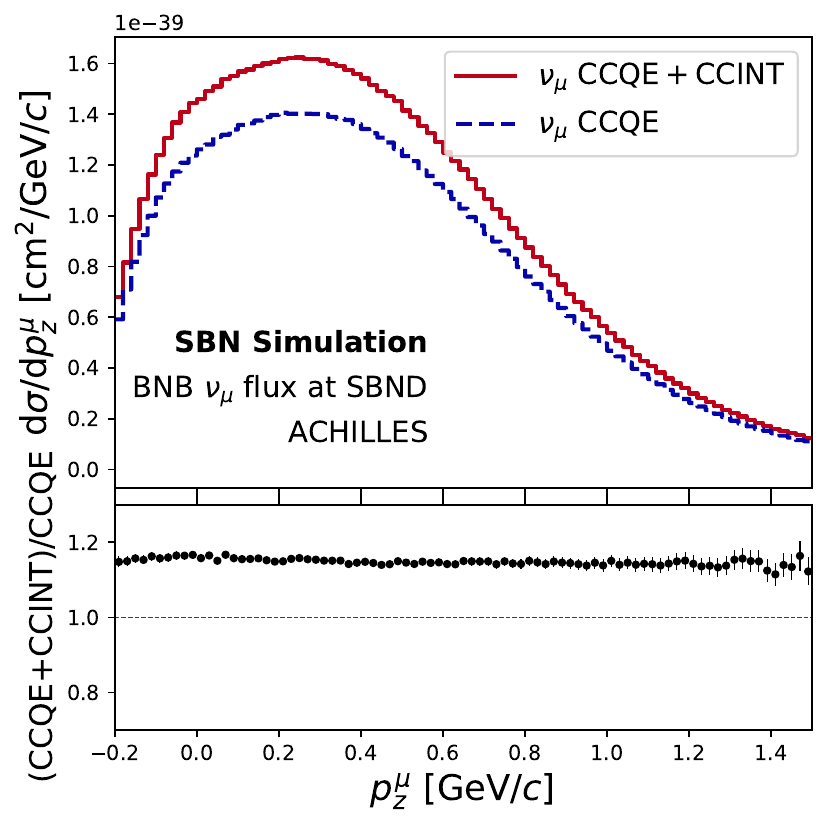}
    \caption{Comparison of the $\nu_\mu$ CCQE cross section with (red, solid) and without (blue, dashed) the interference effect (from Ref.~\cite{LovatoRoccoSteinberg_2025}) computed in ACHILLES v0.3.1, integrated over the BNB flux at SBND. The distributions are shown in terms of the energy and momentum transfer, as well as the muon transverse and longitudinal momentum.}
    \label{fig:QE-interference}
\end{figure*}

The \AR{23} model implements one-body lepton-nucleus scattering (where a neutrino interacts with a single nucleon and knocks it out of the nucleus) and two-body scattering (where the neutrino interacts with a correlated nucleon-nucleon pair, knocking the pair out of the nucleus) as separate processes.
It adds their contributions incoherently; that is, it calculates the cross sections of ``1p1h'' and ``2p2h'' processes and adds them together (incoherent addition of cross sections is indicated with $\oplus$, keeping notation consistent with \cite{AndreopoulosEtAl_2015}):
\begin{equation*}
    \sigma_{\mathrm{knockout}} = \sigma_{1p1h} \oplus \sigma_{2p2h}\,.
\end{equation*}
However, this approach neglects the quantum-mechanical effect of interference between the two currents,
\begin{equation*}
    \left|\mathcal{M}_{1p1h}\right|^{2} + \left|\mathcal{M}_{2p2h}\right|^{2} \neq \left|\left(\mathcal{M}_{1p1h} + \mathcal{M}_{2p2h}\right)\right|^{2}.
\end{equation*}

Recent theoretical work has shown that the interference meaningfully impacts the cross section, with strong disagreement between different approaches. Ref.~\cite{LovatoRoccoSteinberg_2025} found a $\sim 10$\% enhancement to the one-particle knockout transverse response on $^{12}$C. This result is corroborated by a similar enhancement observed in first-principles Green's function Monte Carlo (GFMC) calculations~\cite{PhysRevLett.117.082501, Lovato:2017cux} and has been externally replicated~\cite{FrancoMunoz:2022jcl, FrancoMunoz:2023zwd}. However, other independent calculations instead find a destructive interference to the one-particle knockout transverse response, with a size of about 5\% on $^{12}$C~\cite{Casale:2025em}.

In light of this situation, we elect to incorporate the interference enhancement as a two-sided uncertainty, which therefore allows for the possibility of a destructive interference in the cross section within the systematic model. As the model in Ref.~\cite{LovatoRoccoSteinberg_2025} predicts the largest deviation from the CCQE cross section, we treat it as an envelope. We make use of the interference implementation in the ACHILLES event generator on $^{40}$Ar \cite{PhysRevD.107.033007} at version v0.3.1.

The impact of the interference on the CCQE cross section computed by ACHILLES is shown in Fig.~\ref{fig:QE-interference}. The interference increases the cross section on $^{40}$Ar by about 20\%. This impact is larger than for $^{12}$C, and is due to the combinatorial effect in a larger nucleus of requiring a spectator nucleon alongside the ejected nucleon. The impact on the cross section is mostly in the normalization; the ratios of the final-state lepton momentum distributions with and without interference are mostly flat.

As in Sec.~\ref{sec:GroundState}, the systematic uncertainty is implemented as a template reweight in $(E_\nu, q_0, q_3)$, binned in $q_0$. The template is built from the ratio of the ACHILLES CCQE+CCINT to CCQE cross section, and then applied in SBN Monte Carlo simulation to the GENIE CCQE model.

A dial value of 1 indicates the full strength of the model as given by ACHILLES's implementation of Ref. \cite{LovatoRoccoSteinberg_2025}; negative dials act as a suppression of the CCQE cross section. In that way, the implementation of the uncertainty associated with the interference acts as an envelope encompassing all three interference models aforementioned.

\section{Multi-Nucleon Scattering Uncertainties}
\label{sec:MEC}
\begin{figure}[t]
    \centering
    \includegraphics[width=\linewidth]{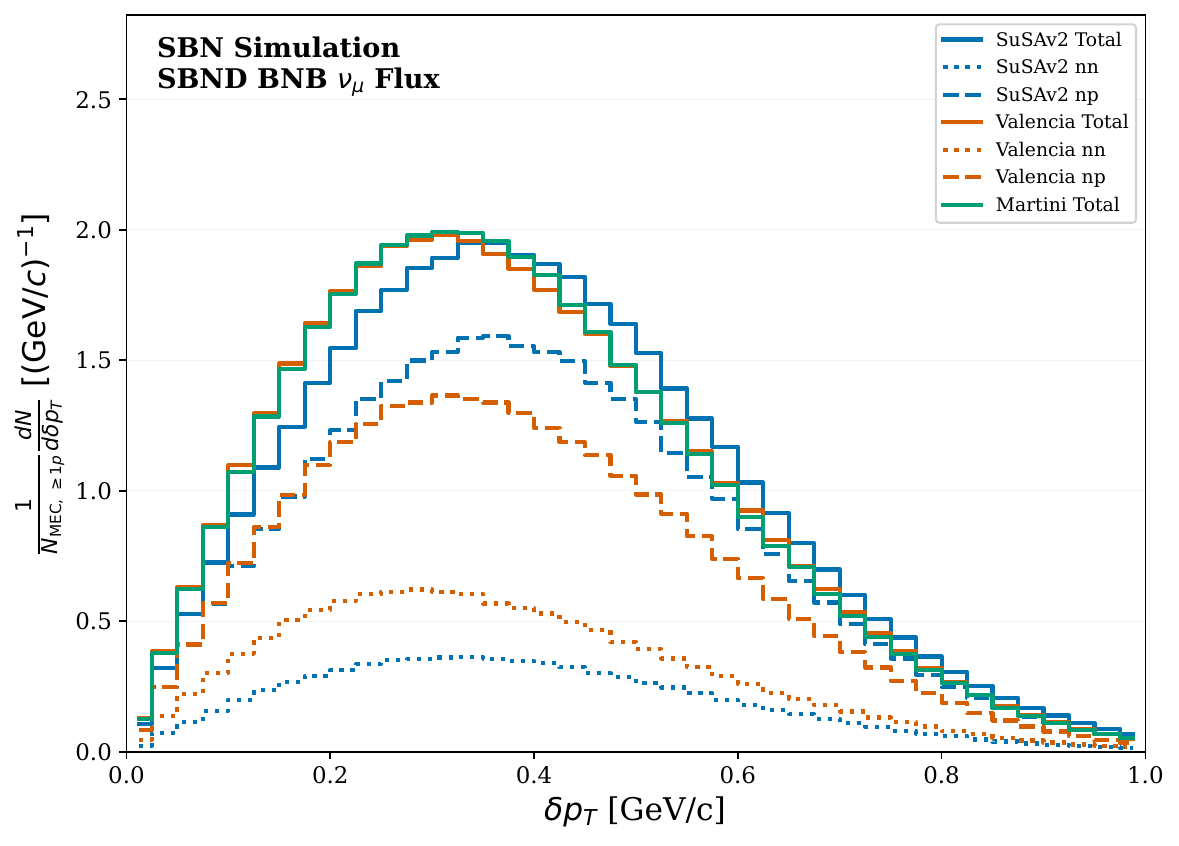}
    \caption{Comparison of the normalized transverse kinematic imbalance, $\delta p_T$, for
$\nu_\mu$ 2p2h interactions on $^{40}$Ar
in the SBND BNB flux. The proton is defined as the
highest-momentum proton after final-state interactions (FSI). Solid curves show
the total SuSAv2, Valencia, and Martini predictions, while dotted and dashed
curves show the initial $nn$ and $np$ pair contributions for SuSAv2 and
Valencia, respectively. Each total distribution is normalized to unit area over
the displayed range.
}
    \label{fig:MEC_model_comparison_initial_pair_split_dpt_nuisance_NUMU}
\end{figure}

In 2p2h interactions, the weak force couples through two-body currents and excites multi-nucleon states within the nucleus~\cite{Megias:2016ccm}. These interactions contribute to charged-current neutrino-nucleus scattering and are labeled as MEC events in GENIE. GENIE \AR{23} incorporates systematic uncertainties on 2p2h events as a normalization uncertainty of 50\%, as well as an uncertainty on how the energy and momentum are distributed between the two nucleons in the pair~\cite{GENIE:2021npt, MicroBooNE:2021ccs}. In this work, we extend those uncertainties to account for model differences in energy and momentum transfer, as well as in the relative fraction of $nn$ and $np$ initial-state pairs.

Three complementary 2p2h models are implemented in the GENIE neutrino interaction generator: Valencia~\cite{schwehr2017genieimplementationificvalencia, PhysRevC.83.045501}, SuSAv2~\cite{Megias:2014qta, Dolan:2019susav2}, and Martini~\cite{Martini:2009uj, Russo:2025martini}. As an example of the differences among the SuSAv2, Valencia, and Martini models, a plot of the transverse kinematic imbalance variable is shown in Fig.~\ref{fig:MEC_model_comparison_initial_pair_split_dpt_nuisance_NUMU}. The three models predict different event kinematics, as well as differences in the relative rates of initial-state nucleon-pair type.

\begin{figure*}[t]
    \centering
    \includegraphics[width=1.0\linewidth]{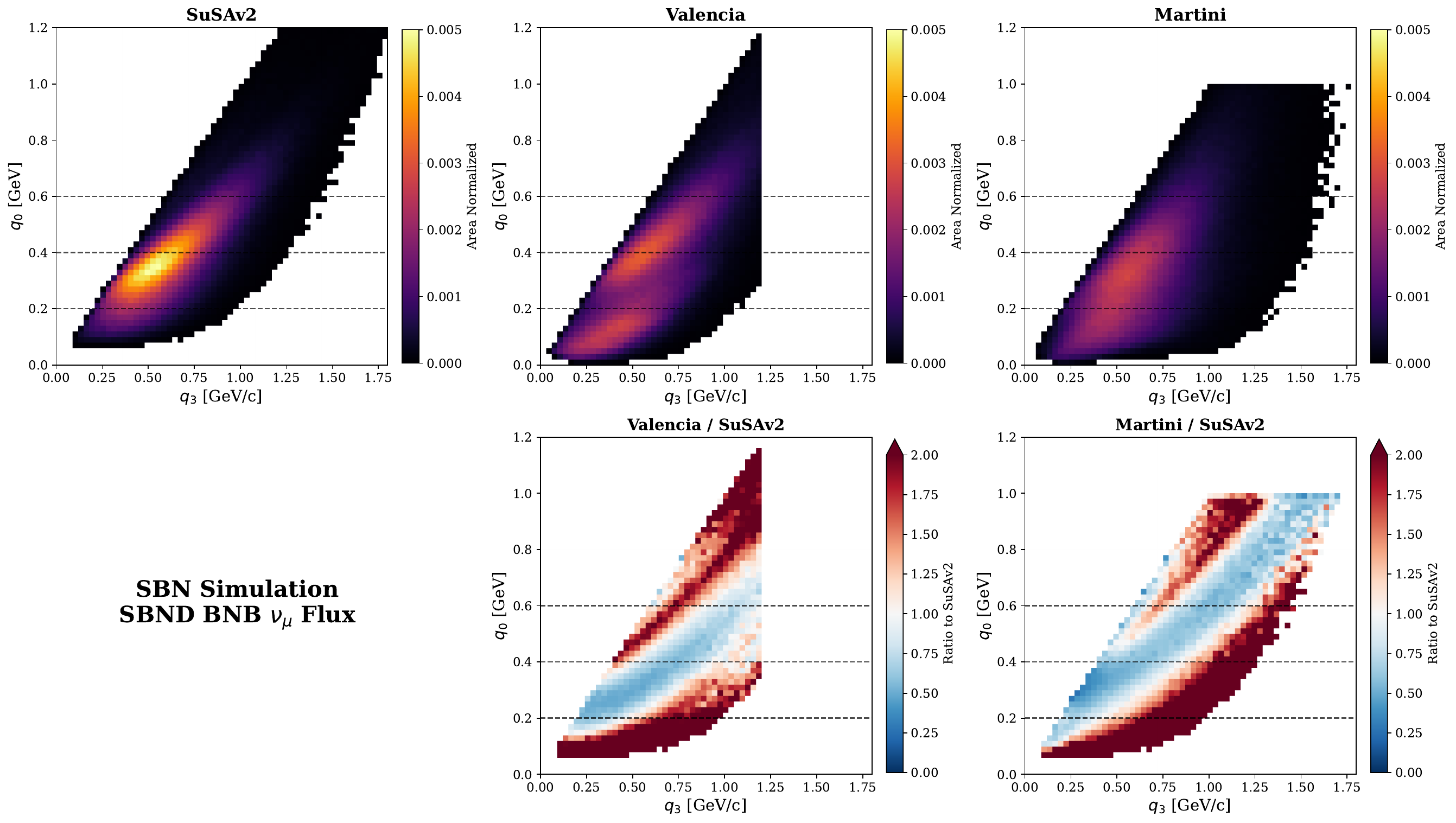}
    \caption{Comparison of the three 2p2h models: SuSAv2, Valencia, and Martini in $\left(q_3, q_0\right)$ generated with the SBND BNB flux. The top row shows the area-normalized event density for each model, highlighting where the model strength is concentrated in $\left(q_3, q_0\right)$ phase space. Horizontal dashed lines indicate the $q_0$ bin boundaries used by the reweighting knobs $q_0=(0.2,0.4,0.6)$ GeV. The bottom row quantifies shape differences between SuSAv2 and each of the other two models (Valencia and Martini) through pairwise ratios of the normalized distributions.}
    \label{fig:MEC_model_comparison_q0_q3_2d}
\end{figure*}

We apply the differences in the models as a systematic variation assessed around the SuSAv2 model applied in \AR{23}. As introduced in Sec.~\ref{sec:GroundState}, we implement the systematic uncertainty as a template reweight in $(E_\nu, q_0, q_3)$. We construct separate templates for the initial-state nucleon-pair type, $nn$ or $np$. The Valencia and SuSAv2 models provide separate initial-state $nn$ and $np$ contributions, whereas the Martini model provides only an inclusive prediction. For Martini, we apply the SuSAv2 $nn/np$ fraction map to the inclusive Martini $(q_{0},q_{3})$ distribution. The resulting components are then rescaled such that the global $nn:np$ fraction matches that predicted by SuSAv2. The resulting Martini weights reproduce the inclusive Martini $(q_{0},q_{3})$ shape while preserving the global $nn:np$ composition predicted by SuSAv2.

We define dials in bins of $q_{0}$, with each dial applying a weight that transitions from the nominal model, SuSAv2, to the alternate model, either Valencia or Martini, within the corresponding $q_{0}$ range. Outside this range, the nominal SuSAv2 prediction is preserved. Separate sets of dials are defined for the SuSAv2-to-Valencia and SuSAv2-to-Martini transitions, as shown in Fig.~\ref{fig:MEC_model_comparison_q0_q3_2d}.
The reweighting approach was validated by comparing the weighted SuSAv2 distributions with the corresponding Valencia and Martini predictions.
As is visible in Fig.~\ref{fig:MEC_model_comparison_q0_q3_2d}, both the Martini and Valencia models have a broader spectrum at low $q_0$ than the SuSAv2 model. At high $q_0$, the SuSAv2 MEC hadron tensors extend over a wider range of energy transfer, extending the spectrum somewhat higher. In the bulk of the spectrum, the three models have different shape effects arising from the underlying modeling choices. The split of the model variation into $q_0$ bins imbues the uncertainties with greater shape freedom across this spectrum.

\section{Final State Interaction Uncertainties}
\label{sec:FSI}
Neutrino interactions typically occur deep inside the nucleus. As a result, hadrons involved in the interaction must propagate through the dense nuclear medium before escaping to be observed in the interaction final state. About half of hadrons re-interact inelastically in final-state interactions (FSI) within the nucleus before escaping~\cite{Ershova:2022jah, Dytman:2021ohr}. FSI can induce additional momentum transfer to the outgoing hadron, eject additional particles, and/or absorb the hadron. In this work, we focus on pion-less final states, which puts an emphasis on nucleon (proton and neutron) FSI and on pion absorption, where a pion produced in the neutrino interaction is subsequently absorbed by the nucleus. These are discussed in Sec.~\ref{sec:NFSI} and Sec.~\ref{sec:PionAbsorption}, respectively.

\subsection{Nucleon Final State Interactions}
\label{sec:NFSI}

The \AR{23} model applies the hA2018 simulation of nuclear FSI~\cite{Dytman:2021ohr}. This code emulates nucleon FSI as a single-step process where the nucleon re-scatters with some probability. In the case of an interaction, the type of scatter is chosen probabilistically from one of four modes.
\begin{enumerate}
    \item Inelastic (Inel): The nucleon scatters elastically off another nucleon, removing it from the nucleus (this is ``inelastic'' with respect to the nuclear state).
    \item Charge exchange (CEx): The nucleon scatters off another nucleon, exchanging its charge in the process.
    \item Knockout (KO): The nucleon knocks out more than one additional nucleon in the scatter (as opposed to Inel, where exactly one additional nucleon is removed).
    \item Pion production ($\pi$-Prod): A pion is produced in the interaction, also potentially knocking out an additional nucleon.
\end{enumerate}
Although the simulation of FSI as a single scatter is limiting, the choice of which interaction mode to apply in the scatter is computed from a model of nucleon-nucleus (as opposed to nucleon-nucleon) scattering, which partially ameliorates the issue. Furthermore, hA2018 is currently the only FSI model that is reweightable, as is necessary to apply systematic uncertainties. Within the context of hA2018, there are two relevant features on which to apply systematic uncertainties: whether the scatter occurs, and what channel any interaction occurs through.

\subsubsection{Mean Free Path Uncertainty}

The nuclear transparency is encapsulated by the mean free path of the hadron in the nuclear medium. This quantity is partially controlled by the overall nucleon-nucleus cross section, which is well understood~\cite{Wellisch:1996xm}. However, other relevant effects, such as how to include nucleon-nucleon correlations in the nuclear density and how the nuclear medium is sampled, lead to a different effective mean free path. Differing implementations of these features among different simulations (such as hA2018, INCL~\cite{Heikkinen:2008zz}, and ACHILLES~\cite{PhysRevD.107.033007}) lead to disagreements on the overall nucleon transparency of about 15--20\%~\cite{Dytman:2021ohr, Liu:2025hpl, Isaacson:2020wlx}. Accordingly, GENIE assesses a flat 20\% uncertainty on the hadron mean free path in hA2018~\cite{AndreopoulosEtAl_2015}. In this work, we have extended this uncertainty to vary separately in four bins of nucleon kinetic energy (0--\SI{150}{MeV}, 150--\SI{300}{MeV}, 300--\SI{600}{MeV}, and $>$\SI{600}{MeV}) chosen to approximately equally partition the event rate from the BNB. This partition encapsulates the possibility that the true mean free path differs from that of hA2018 differently at different nucleon kinetic energies, and therefore provides oscillation fits with more shape freedom with which to model cross section effects.

\subsubsection{Interaction Channel Uncertainty}

\begin{figure}[t]
    \includegraphics[width=0.49\textwidth]{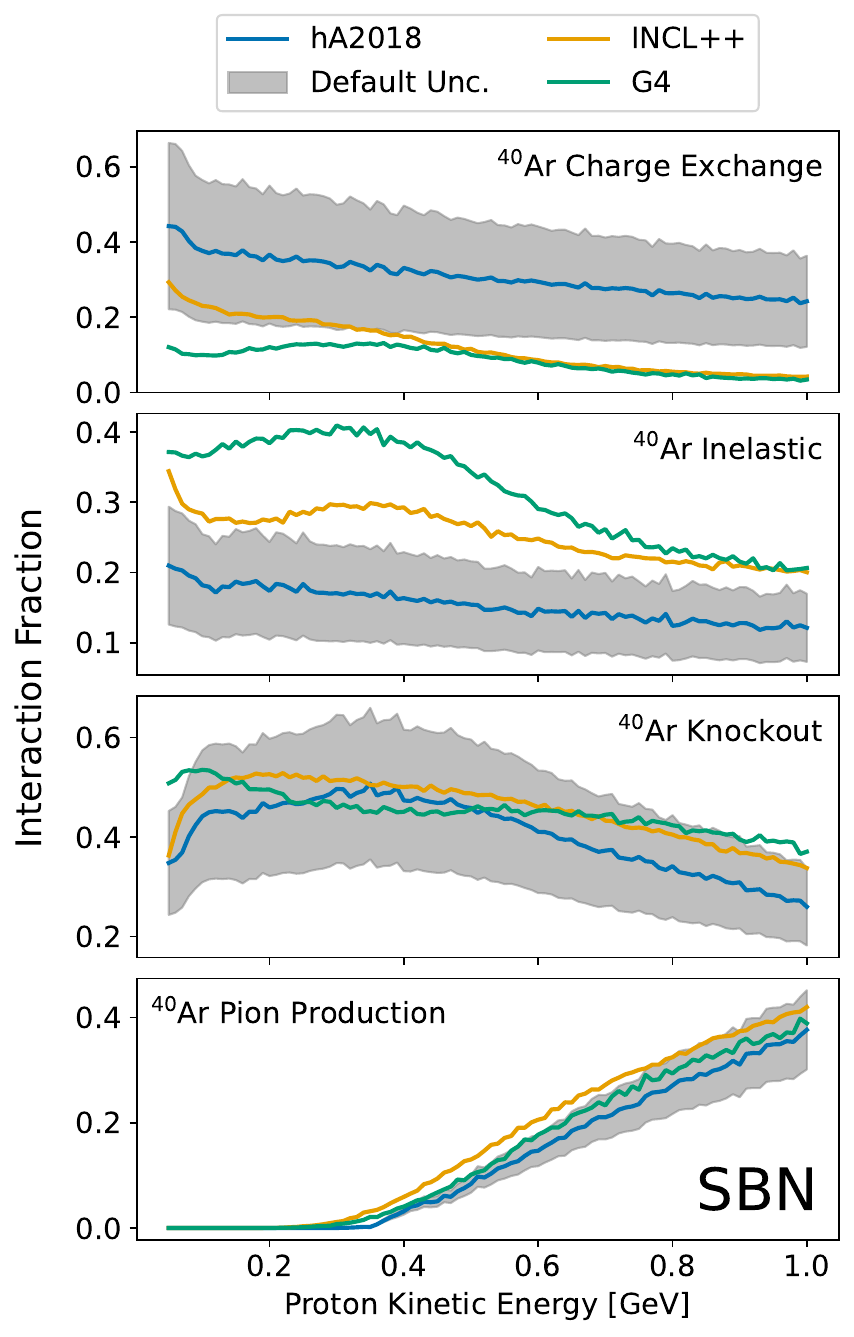}

    \caption{Fraction of each nucleon FSI mode predicted by hA2018~\cite{Dytman:2021ohr}, INCL~\cite{Heikkinen:2008zz}, and Geant4 (G4) Bertini Cascade~\cite{Wright:2015xia} as a function of nucleon kinetic energy for proton-argon scattering. See Sec.~\ref{sec:NFSI} for explanations of each mode: charge exchange (CEx), inelastic (Inel), knockout (KO), and pion production ($\pi$-Prod). The nominal uncertainty on each mode assessed by GENIE is shaded. For this work, we update to a model spread from hA2018 to the INCL and G4 predictions.}
    \label{fig:FSIModelSpread}
\end{figure}

The second type of systematic uncertainty concerns the relative rates of the different interaction modes in the case of a scatter. At present, there are essentially no data on exclusive nucleon-nucleus interactions with which to guide these uncertainties. GENIE assesses a flat fractional uncertainty on each individual rate~\cite{AndreopoulosEtAl_2015}. To better inform these uncertainties, we have implemented a model spread uncertainty, comparing the different relative rates of interaction modes across hA2018, INCL~\cite{Heikkinen:2008zz}, and Geant4 (G4) Bertini Cascade~\cite{Wright:2015xia}. These are shown in Fig.~\ref{fig:FSIModelSpread}, which compares the relative rates of each interaction mode in nucleon-argon scattering across each model. The modeling of nucleon-argon scattering, with the nucleon external to the nucleus, benchmarks the analogous process of FSI where the nucleon is inside the nucleus.

There is significant spread between the different model predictions, which in some cases is smaller than the uncertainty assessed on hA2018 and in other cases is larger. We have elected to update the uncertainty to directly apply the model spread. Separate uncertainties weight the interaction channel to match INCL or G4 Bertini cascade at $1\sigma$. The uncertainty is applied separately in each nucleon kinetic energy bin (with the same values as for the mean free path) in order to realistically provide more shape effects in the uncertainty.

\subsection{Pion Absorption}
\label{sec:PionAbsorption}
\begin{figure}[t]
    \includegraphics[width=0.49\textwidth]{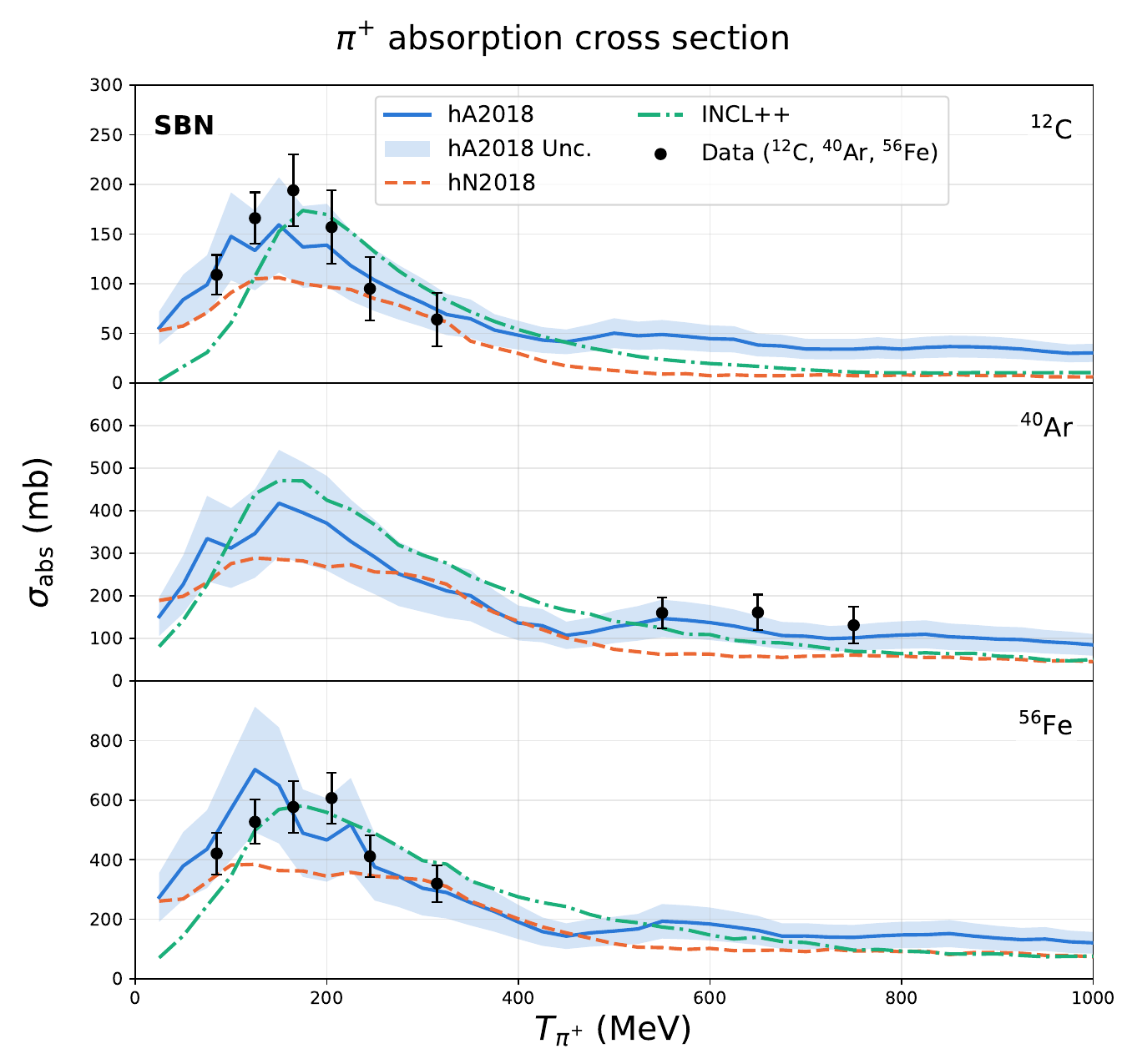}

\caption{$\pi^+$ absorption cross sections on $^{12}$C (top), $^{40}$Ar (middle), and $^{56}$Fe (bottom). Comparison between the hA2018, hN2018, and INCL models. Experimental data for $^{12}$C and $^{56}$Fe from Ref.~\cite{Ashery:1981tq} and for $^{40}$Ar from Ref.~\cite{DUNE:2025zhx}.}
    \label{fig:pionabs}
\end{figure}

Neutrino events with pion production and subsequent absorption contribute to selections with no pions in the final state. In neutrino interactions in the BNB, pions are typically produced at kinetic energies up to a few hundred \si{MeV}. In this energy range, the cross section for pion absorption is enhanced due to the $\Delta$ resonance~\cite{Ashery_PionAbs}, so it is an important FSI to consider. As a validation of the uncertainty assessed by the GENIE FSI model (hA2018) on the pion absorption process, we compare the hA2018 prediction and uncertainty to the hN2018 and INCL simulations~\cite{Dytman:2021ohr, Aoust:2006bq}, as well as experimental data~\cite{Ashery:1981tq, DUNE:2025zhx}, on $^{40}$Ar and similar nuclei. These comparisons are shown in Fig.~\ref{fig:pionabs}. The uncertainty assessed on hA2018 covers the range of disagreement with data measurements, as well as the INCL prediction. We therefore elect to keep the uncertainty on the pion absorption rate the same at this stage, although this may be reexamined in the future.

\subsubsection{Pion Absorption Kinematics}
\label{sec:QuasiDeuteron}
In addition to our validation of the uncertainty on the overall pion absorption rate, we also investigated whether variations in the kinematics of pion absorption events were a relevant uncertainty to consider in the SBN Program. Specifically, we evaluated the uncertainty on the probability of a pion undergoing a quasi-deuteron type of absorption or a multi-nucleon type of absorption.
\par
The $\Delta$-resonant pion absorption can occur either through a quasi-deuteron (QD) interaction or a multi-nucleon (MN) interaction \cite{Ashery_PionAbs}. In the QD process, a pion colliding with a nucleus is absorbed on a pair of nucleons through the $\Delta$ resonance, and two nucleons are emitted.
The MN process is essentially a cascade of QD interactions: $\Delta$ excitations and one-pion-exchanges involving multiple nucleons in the nucleus.
Pions with a lower kinetic energy ($T_{\pi}$) are more likely to undergo QD absorption, while pions with a higher $T_\pi$ are more likely to undergo MN absorption, with the transition region in $T_\pi$ between the two processes dependent on the mass number $A$. With increasing $A$, a lower $T_\pi$ can trigger a multi-nucleon cascade because there are more nucleons for the pion and secondary nucleons to interact with. %
\par
GENIE hA2018 determines which mechanism the absorbing pion will undergo, QD or MN, via an empirical probabilistic split, dependent on $A$ and $T_\pi$. This probability $f_{\text{QD}}$ of a QD absorption is based on scattering data for pions with a kinetic energy between 100 and \SI{240}{\mega\electronvolt} incident on $^{12}$C, $^{27}$Al, $^{58}$Ni, and $^{181}$Ta \cite{McKeown}. For $^{40}$Ar, pion absorption is simulated entirely through QD below $T_{\pi}\simeq 60\text{ MeV}$, and entirely through MN above $T_{\pi}\simeq 290\text{ MeV}$, with a linear interpolation in $f_{\text{QD}}$ between those values.
\par
Quasi-deuteron pion absorption is observable as a characteristic peak in the outgoing proton kinetic energy spectrum of $(\pi,p)$ scattering. In available pion scattering data, this peak is not present for nuclei heavier than aluminum ($A=27$) in the relevant kinematic range \cite{McKeown_1981}. Therefore, we assign an uncertainty on the QD fraction $f_{\text{QD}}$ of 100\% at $3\sigma$ to allow for this process to not be present in argon within the systematic model.
\par
\begin{figure}[t]
\centering
\includegraphics[width=1\linewidth]{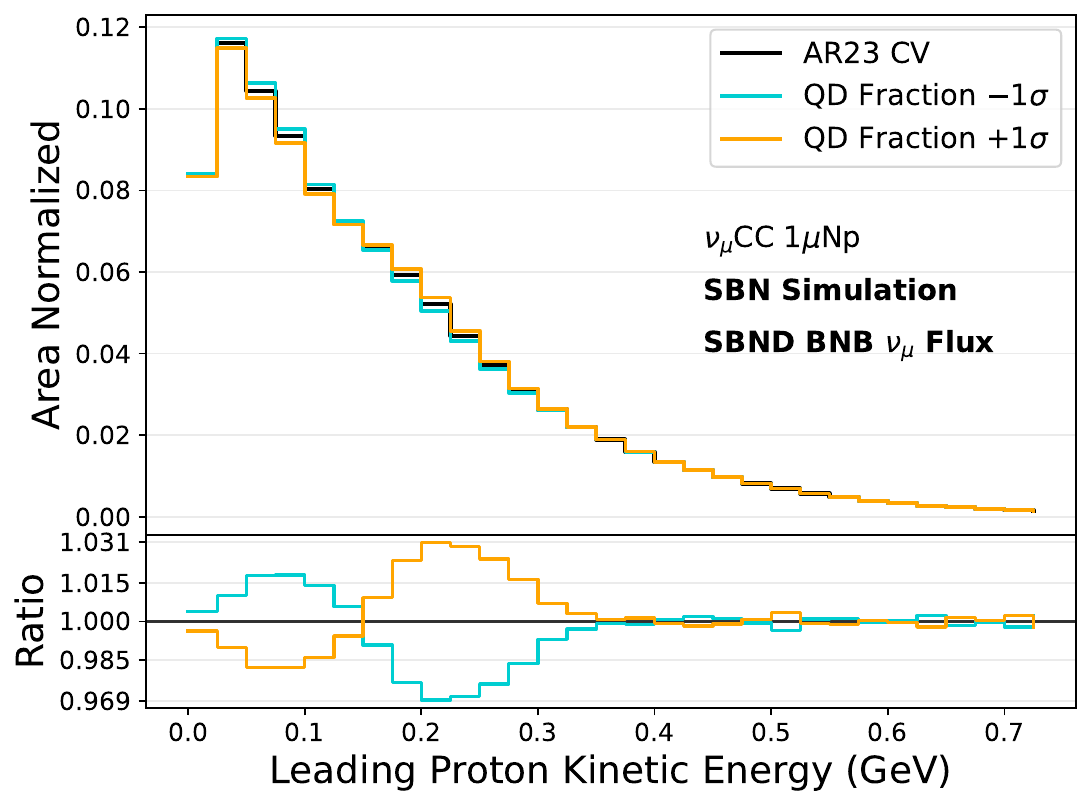}
\caption{Distribution of the final state leading proton kinetic energy for $\nu_\mu$CC $1\mu Np$ events on $^{40}$Ar simulated with the BNB flux, reweighted by the pion absorption quasi-deuteron fraction uncertainty.
}
\label{fig:LeadingProtonKEQDFReweight}
\end{figure}

Fig.~\ref{fig:LeadingProtonKEQDFReweight} shows the distribution of the leading final state proton kinetic energy for $\nu_\mu$CC $1\mu Np$ ($0\pi$) GENIE \texttt{AR23} events on $^{40}$Ar simulated with the BNB flux, reweighted by the QD fraction uncertainty. At leading proton kinetic energy below 0.3 GeV, where most events are concentrated, the effect of the uncertainty is around 3\%.

\section{Impact on SBN Simulation}
\label{sec:SBNReults}
\begin{figure*}[t]
    \centering
    \includegraphics[width=0.49\linewidth]{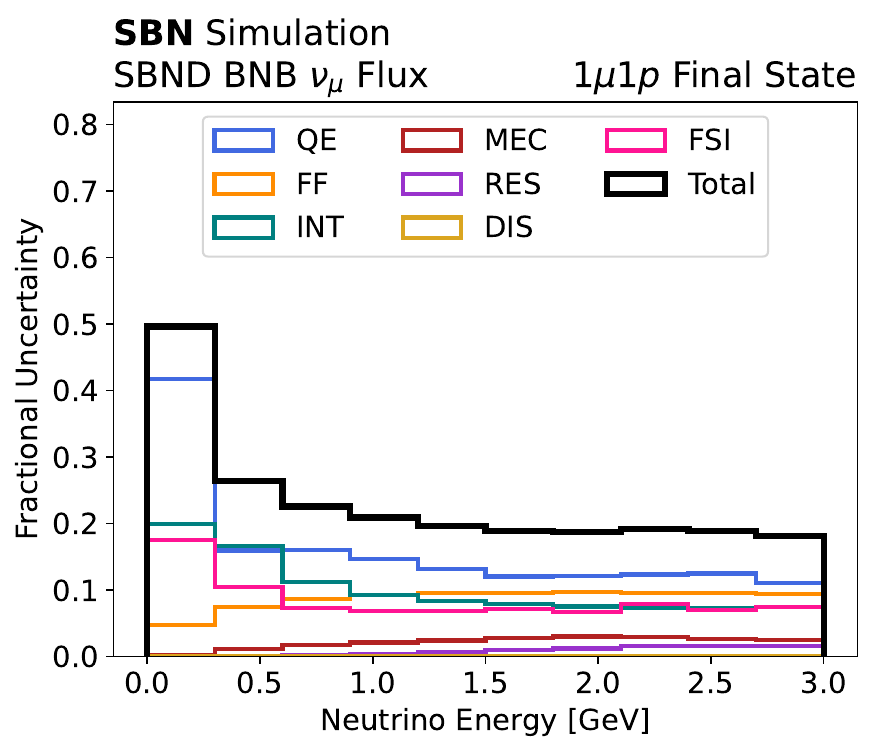}
    \includegraphics[width=0.49\linewidth]{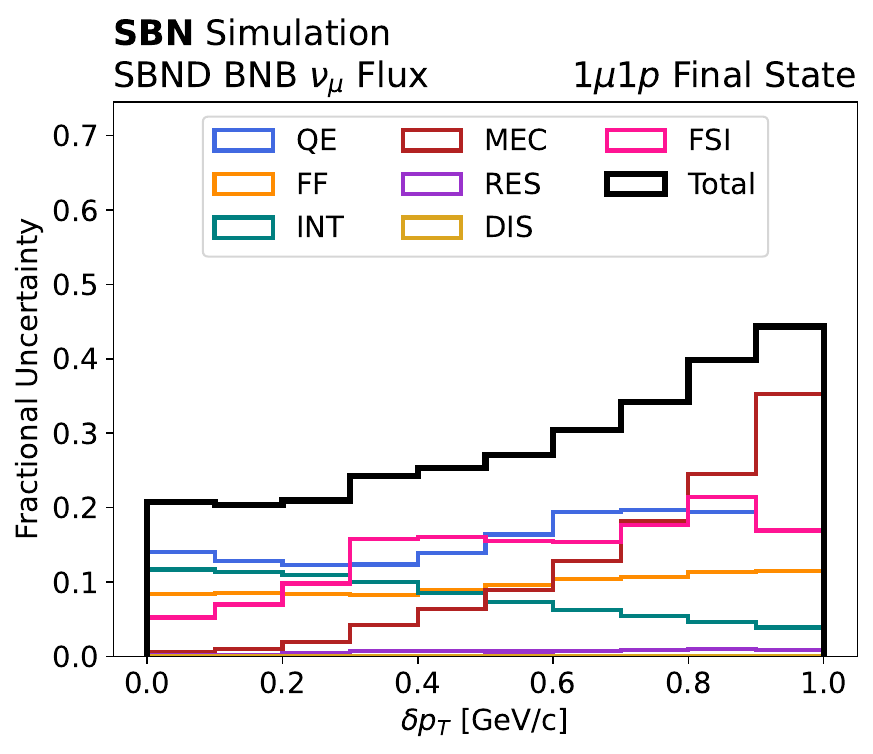}
    \includegraphics[width=0.49\linewidth]{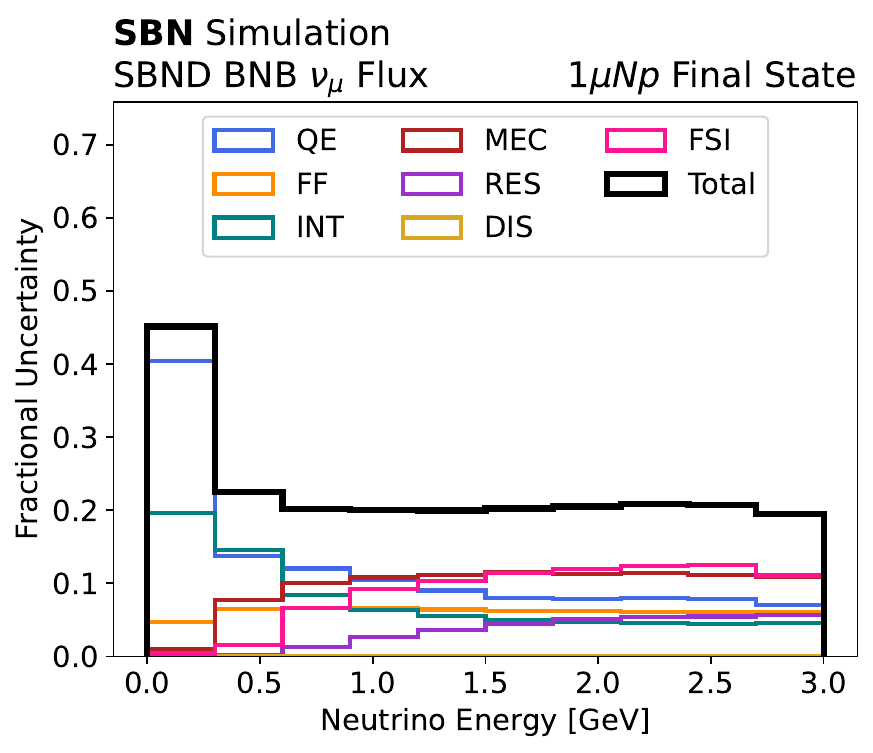}
    \includegraphics[width=0.49\linewidth]{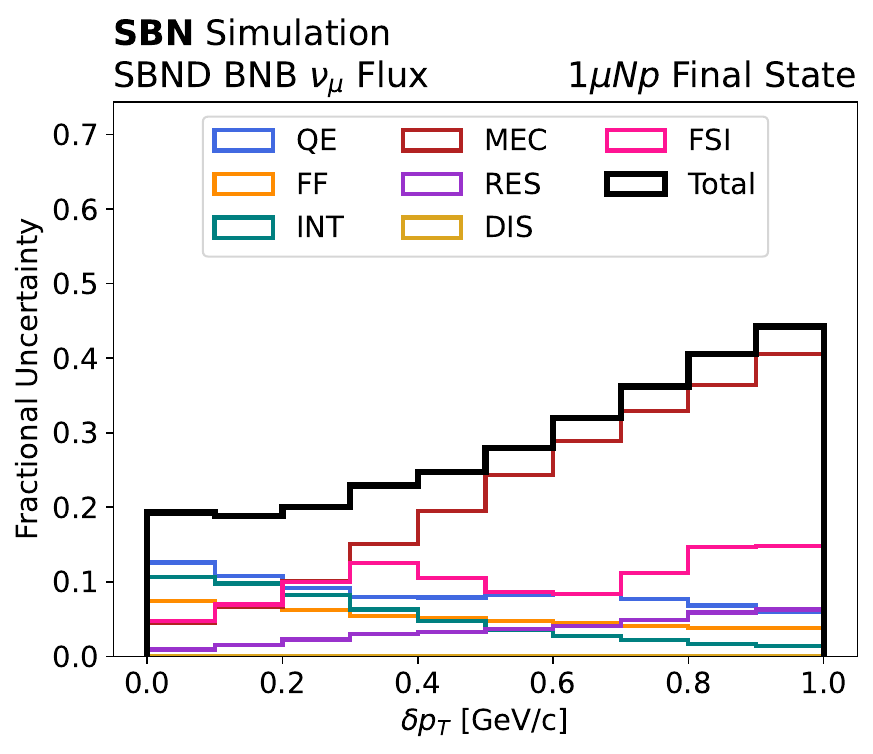}
    \caption{Impact of interaction systematic uncertainties on neutrino interactions with $1\mu1p$ (top) and $1\mu Np$ (bottom) final states in SBND, shown as a function of neutrino energy (left) and transverse momentum (right); see text for details. The results are nearly identical in ICARUS. The uncertainties are divided into categories as: quasi-elastic (QE), meson-exchange current/2p2h (MEC), final-state interactions (FSI), form-factor (FF), resonant (RES), quasi-elastic interference (INT), and deep-inelastic scattering (DIS).}
    \label{fig:result}
\end{figure*}

We show the overall impact of the interaction systematic uncertainties on SBND Monte Carlo simulation in Fig.~\ref{fig:result}. The results are nearly identical in ICARUS. The figures show final states containing one muon ($1\mu$), as well as one proton ($1p$) and one or more protons ($Np$) above a kinetic energy threshold of $T_p > \SI{50}{MeV}$. The final states exclude events containing any charged pion with $T_{\pi^\pm} > \SI{30}{MeV}$ or any neutral pion (no energy threshold). The set of uncertainties applied is listed in the appendix in Table~\ref{tab:SBNUncertainties}.

The overall uncertainty is about 20\%, with higher values at low neutrino energy (where there is significant uncertainty due to different possible quasi-elastic treatments, such as HF-CRPA) and at high transverse momentum (where a variety of effects contribute, and final state interactions and multi-nucleon scattering make a significant impact).

Many of the individual uncertainties in the systematic model are highly degenerate with each other. For example, both the axial form factor uncertainty (Sec.~\ref{sec:AxialFormFactor}) and interference uncertainty (Sec.~\ref{sec:Interference}) largely change the QE normalization, each with secondary impacts on the shape of certain kinematic distributions. Meson exchange current and final-state interaction uncertainties similarly migrate events across single-proton and multi-proton final states. These degeneracies are a necessary part of a robust systematic uncertainty model, and imply that the pull terms of any systematic variation should not be taken entirely literally. For example, pulls on the axial form factor in (e.g.) an oscillation fit do not represent a measurement of that quantity.

\section{Benchmarking against Cross Section Measurements}
\label{sec:Benchmarks}
\begin{figure*}[htb!]
\centering
\includegraphics[width=0.45\linewidth]{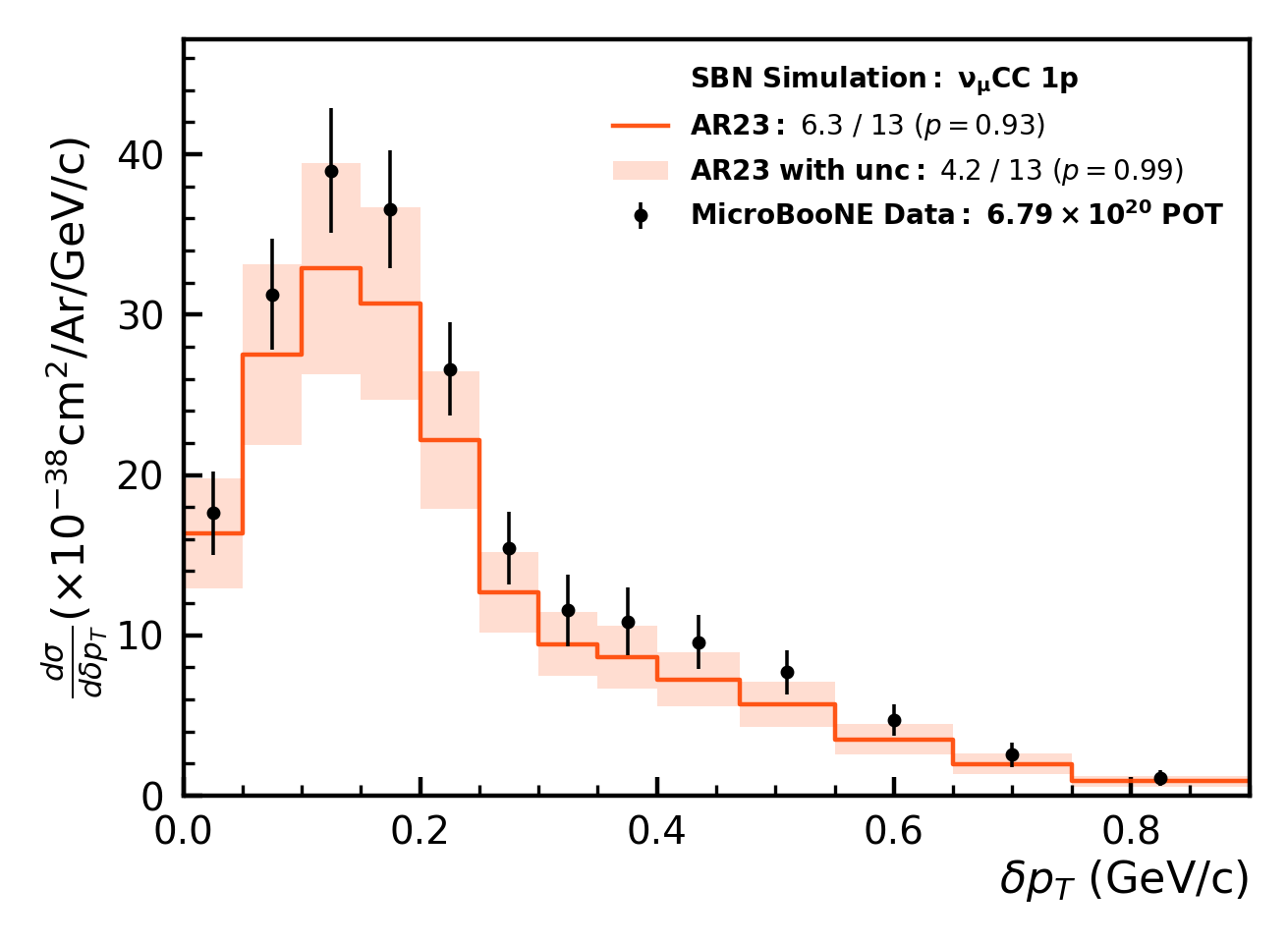}
\includegraphics[width=0.47\linewidth]{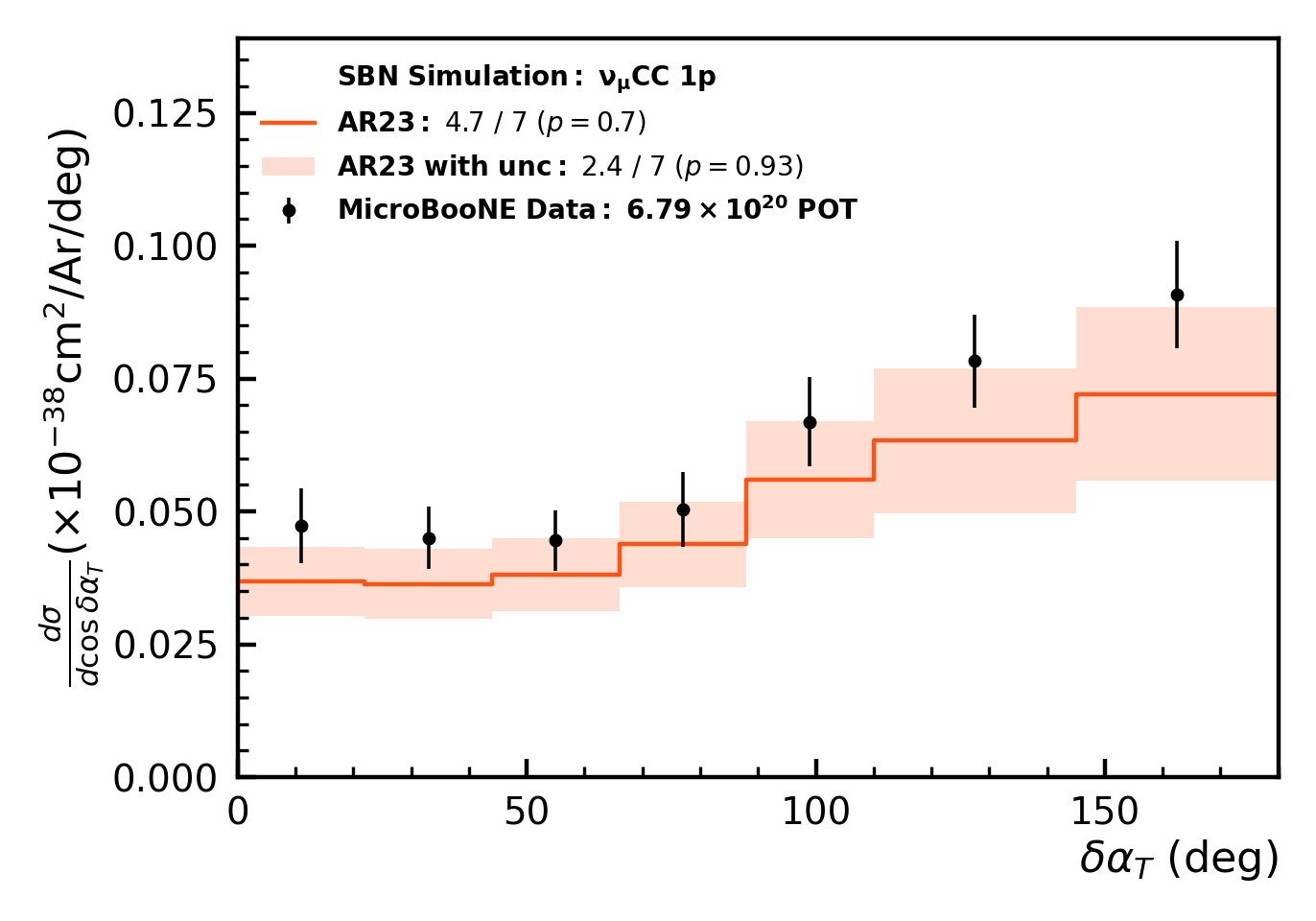}
\caption{
The flux-integrated single-differential cross sections for the CC1p topology as a function of (left) $\delta p_{T}$ and (right) $\delta\alpha_{T}$~\cite{PhysRevLett.134.161802,PhysRevD.108.053002}.
Generator configuration predictions are compared to data.
The error bars show the total uncertainty on the measurement at the 1$\sigma$, or 68\%, confidence level.
The red band shows the systematic uncertainty on \lstinline{AR23}.
The $\chi^{2}$/ndf and $p$-value are shown for both the covariance matrix on the MicroBooNE measurement alone and the MicroBooNE covariance along with the uncertainties in the SBN simulation presented here.
}
\label{ub_cc1p_1d}
\end{figure*}

\begin{figure*}[htb!]
\centering
\includegraphics[width=0.461\linewidth]{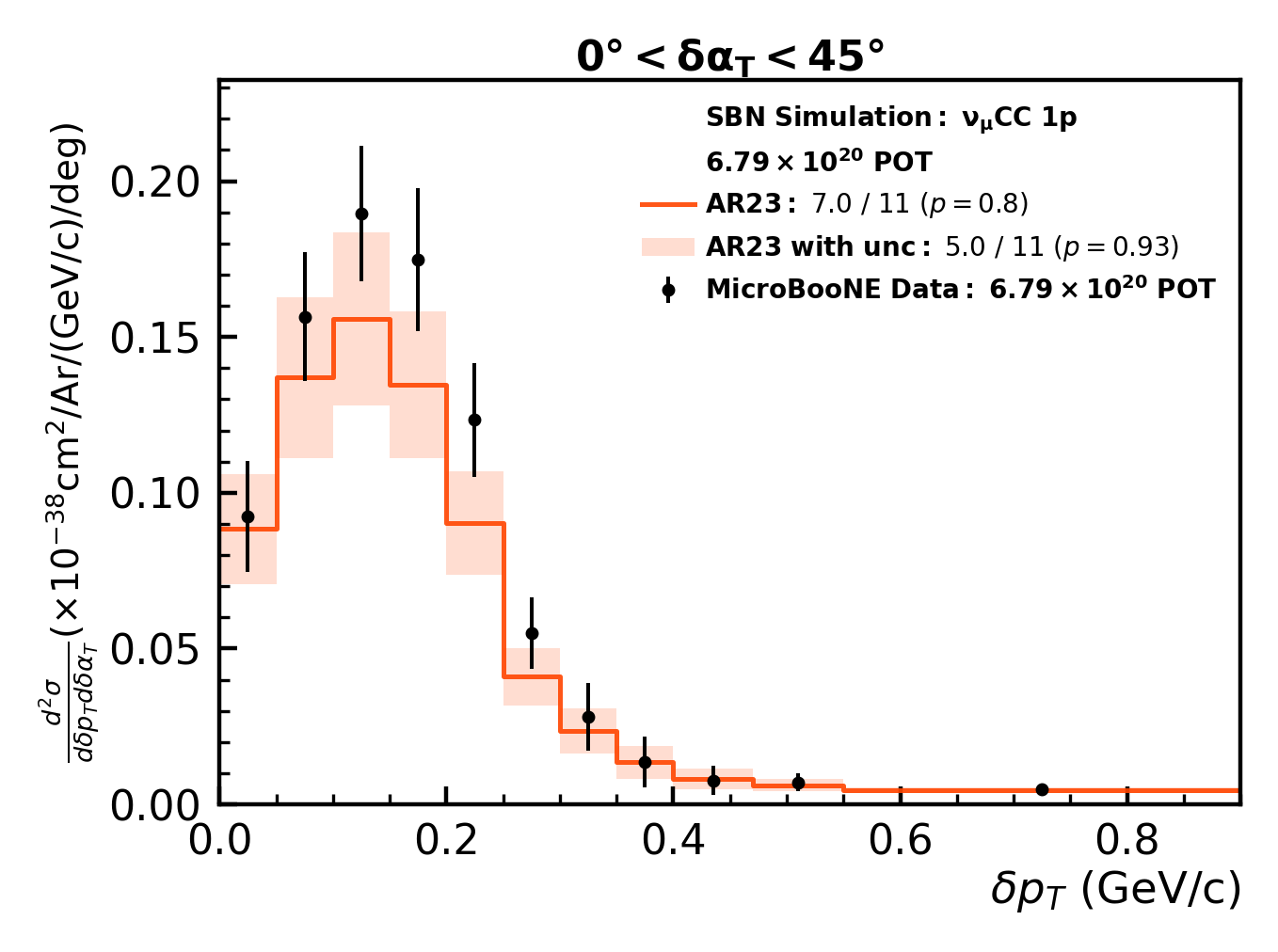}
\includegraphics[width=0.461\linewidth]{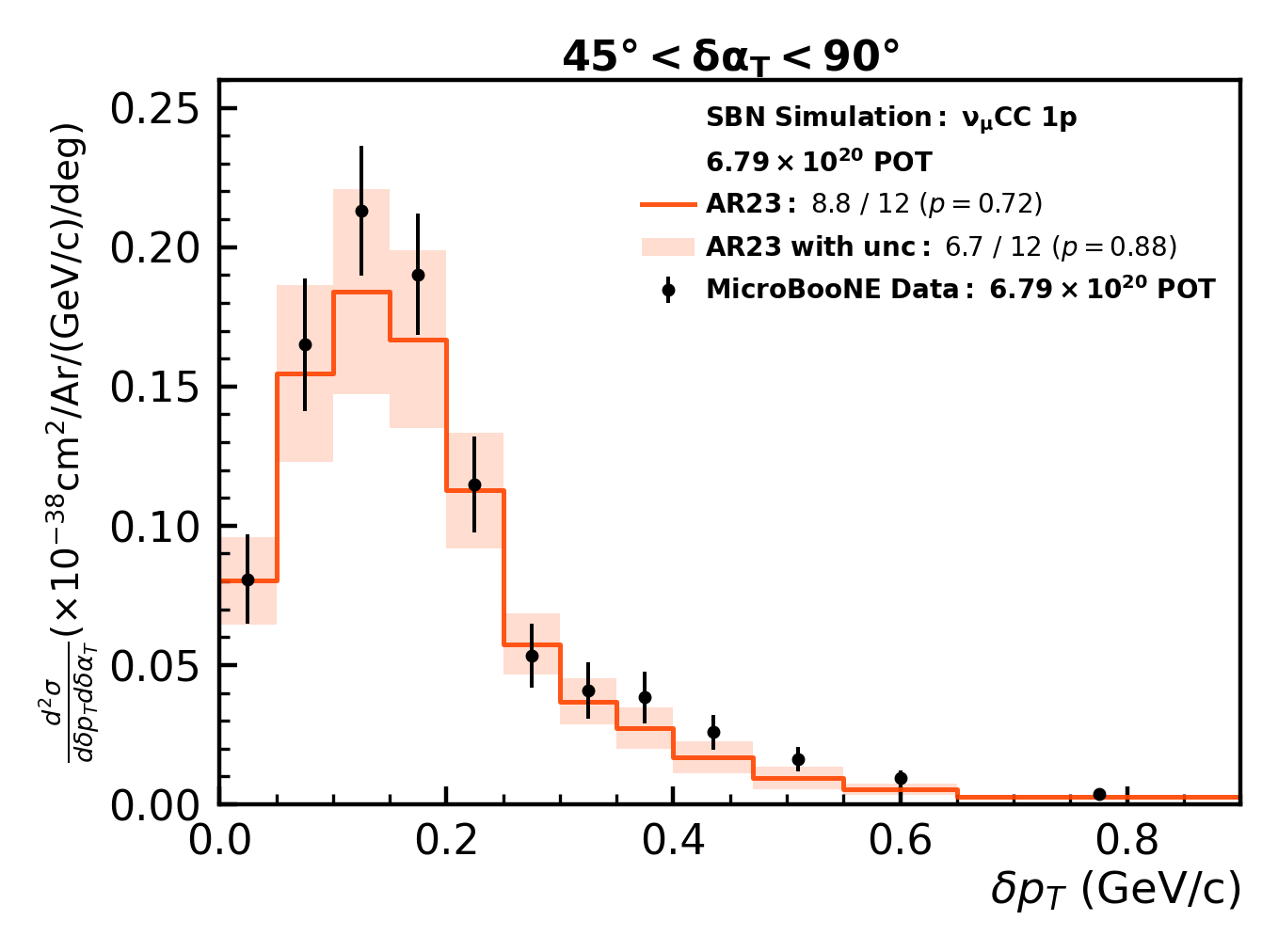}
\includegraphics[width=0.461\linewidth]{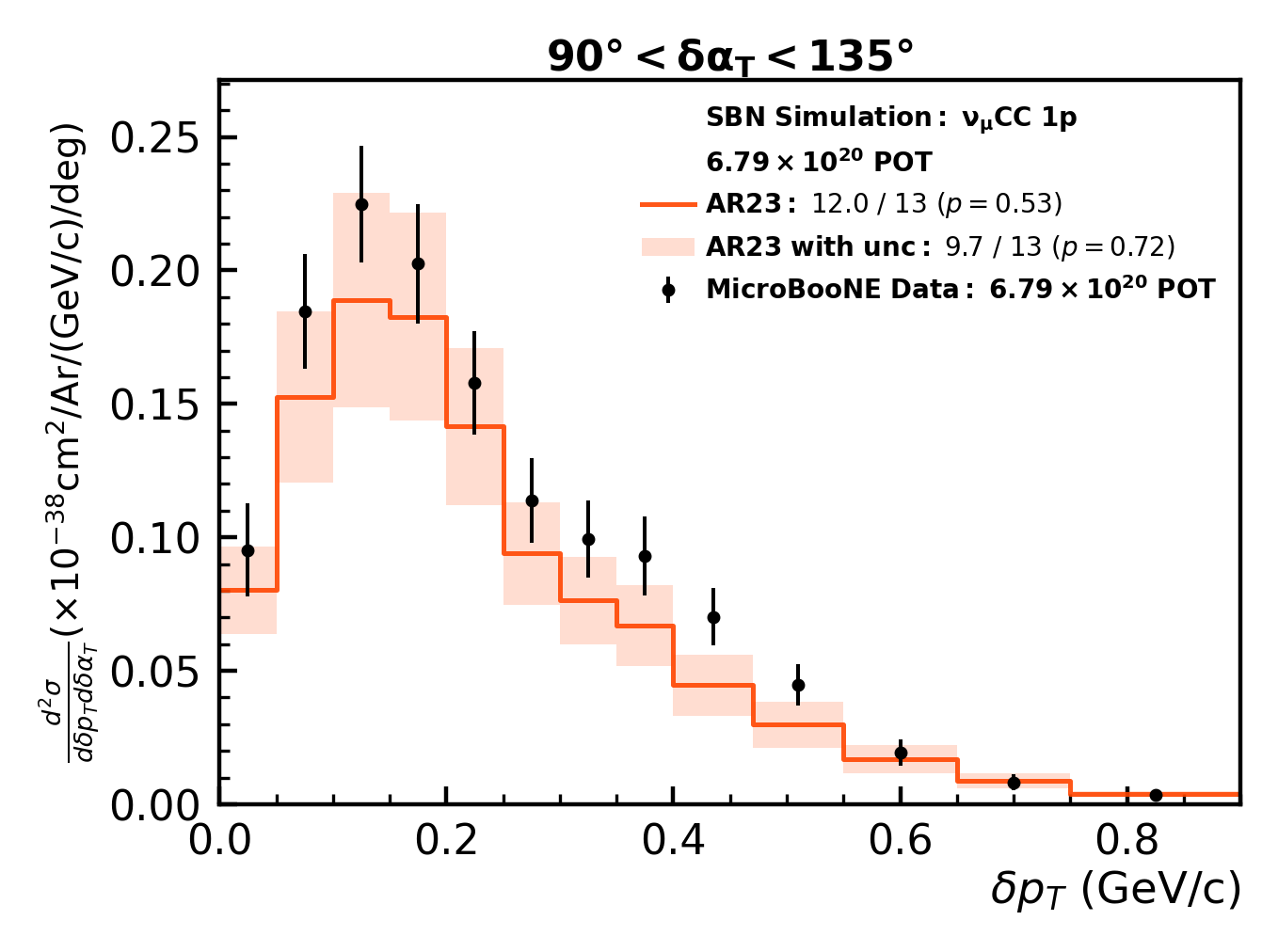}
\includegraphics[width=0.461\linewidth]{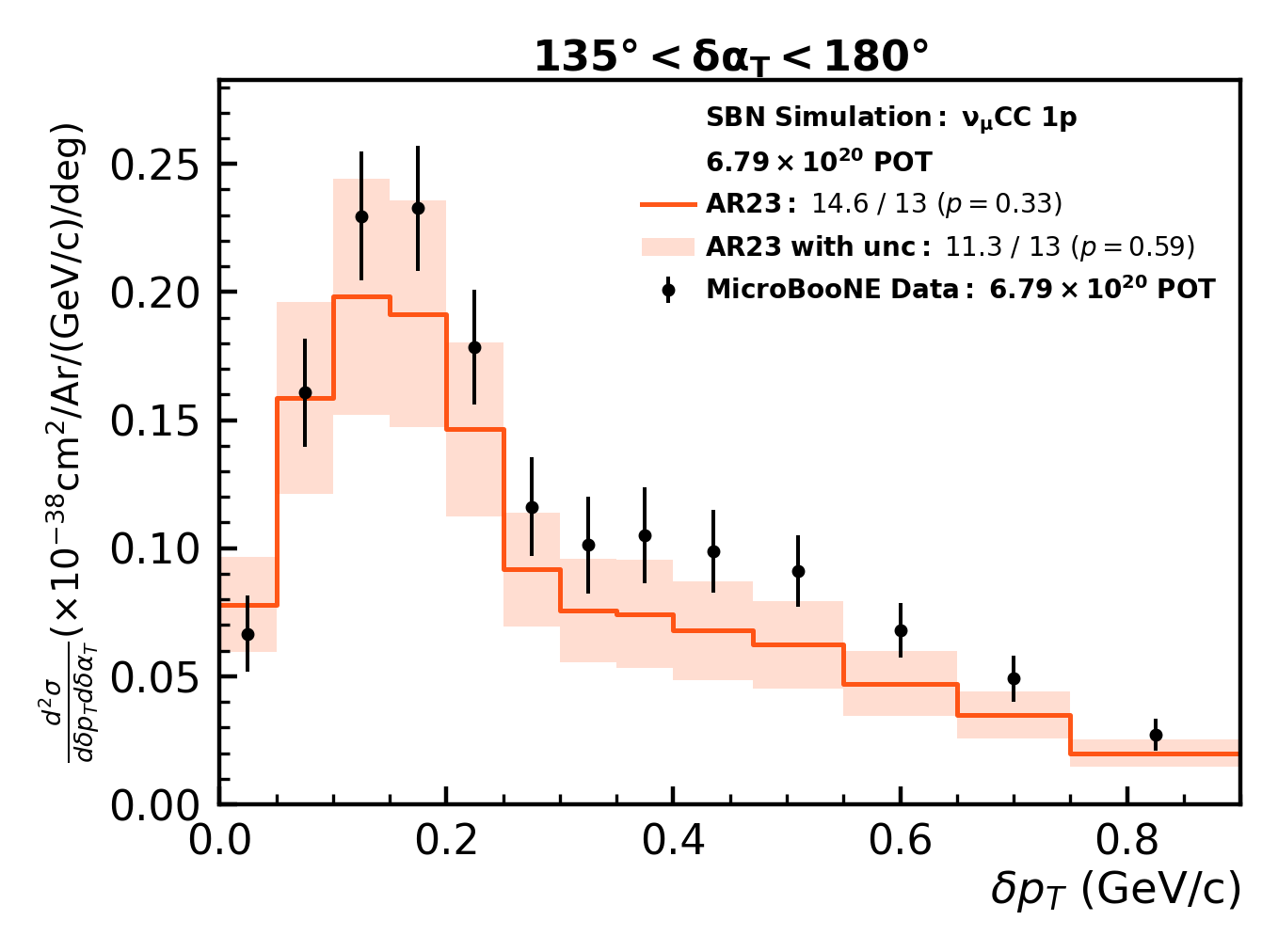}
\caption{
The flux-integrated double-differential cross sections for the CC1p topology as a function of $\delta p_{T}$ in regions of $\delta\alpha_{T}$~\cite{PhysRevLett.134.161802,PhysRevD.108.053002}.
Generator configuration predictions are compared to data.
The error bars show the total uncertainty on the measurement at the 1$\sigma$, or 68\%, confidence level.
The red band shows the systematic uncertainty on \lstinline{AR23}.
The $\chi^{2}$/ndf and $p$-value are shown for both the covariance matrix on the MicroBooNE measurement alone and the MicroBooNE covariance along with the uncertainties in the SBN simulation presented here.
}
\label{ub_cc1p_2d}
\end{figure*}

To validate the implementation and applicability of the cross section uncertainties introduced in this work, we compare the resulting predictions to a selection of published measurements from the MicroBooNE Collaboration.
MicroBooNE provides a particularly useful set of validation data because its cross section program includes measurements of different interaction topologies and kinematic observables on $^{40}$Ar.
We focus primarily on the $\nu_\mu$ CC1p and CC2p measurements, which probe different aspects of the hadronic final state and are sensitive to nuclear effects, multinucleon interactions, and final-state interactions.
We additionally consider the inclusive $\nu_\mu$ measurement as a complementary test of the model in a more inclusive topology.
Together, these measurements provide a range of validation cases with different sensitivities to the underlying interaction model and associated systematic uncertainties.

In order to validate the implementation of the uncertainties presented in this work, we first compare our predictions to the flux-integrated charged-current single-proton ($\nu_{\mu}$CC$1p$) cross section measurements reported by the MicroBooNE Collaboration~\cite{PhysRevLett.134.161802,PhysRevD.108.053002}.
We use the published single-differential cross sections in transverse kinematic imbalance (TKI) variables~\cite{Lu:2015tcr}, together with the full bin-to-bin covariance matrices provided by the collaboration.
The signal corresponds to $\nu_\mu$ charged-current interactions with exactly one proton above a \SI{300}{MeV/c} momentum threshold and no pions in the final state.
The comparison is performed for the flux-integrated differential cross sections as functions of the TKI observables $\delta p_T$ and $\delta \alpha_T$.

\begin{figure*}[htb!]
\centering
\includegraphics[width=0.31\linewidth]{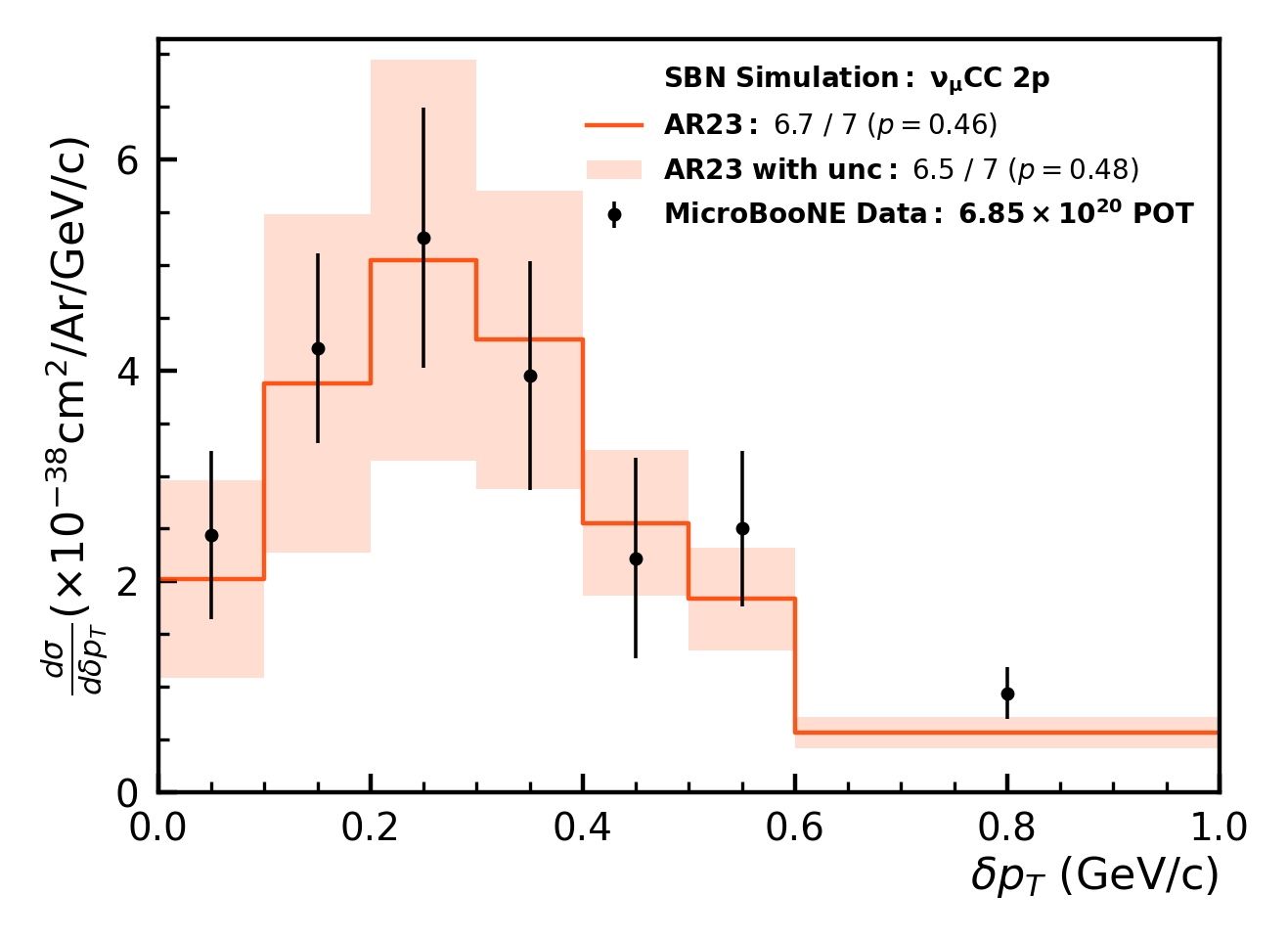}
\includegraphics[width=0.32\linewidth]{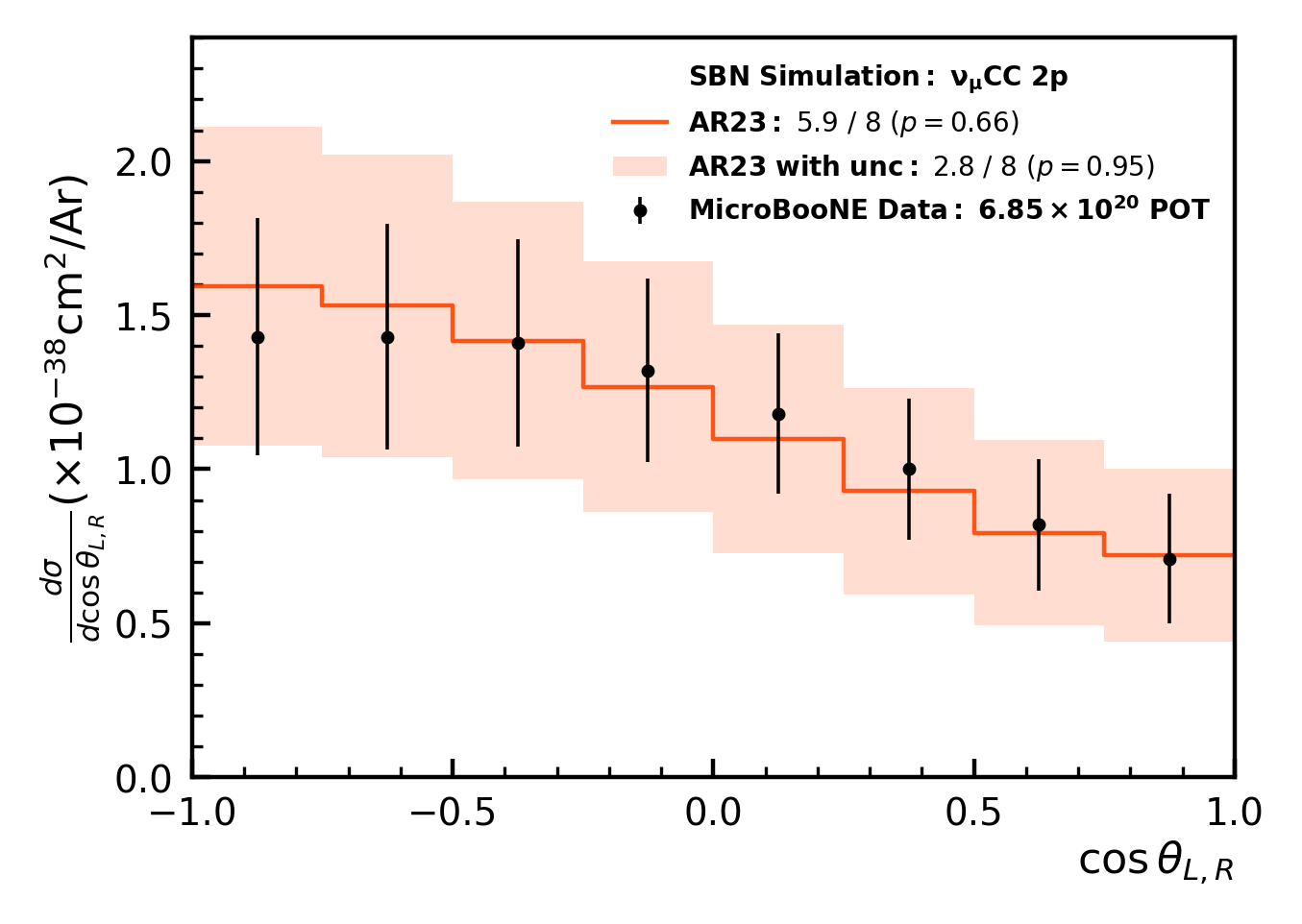}
\includegraphics[width=0.31\linewidth]{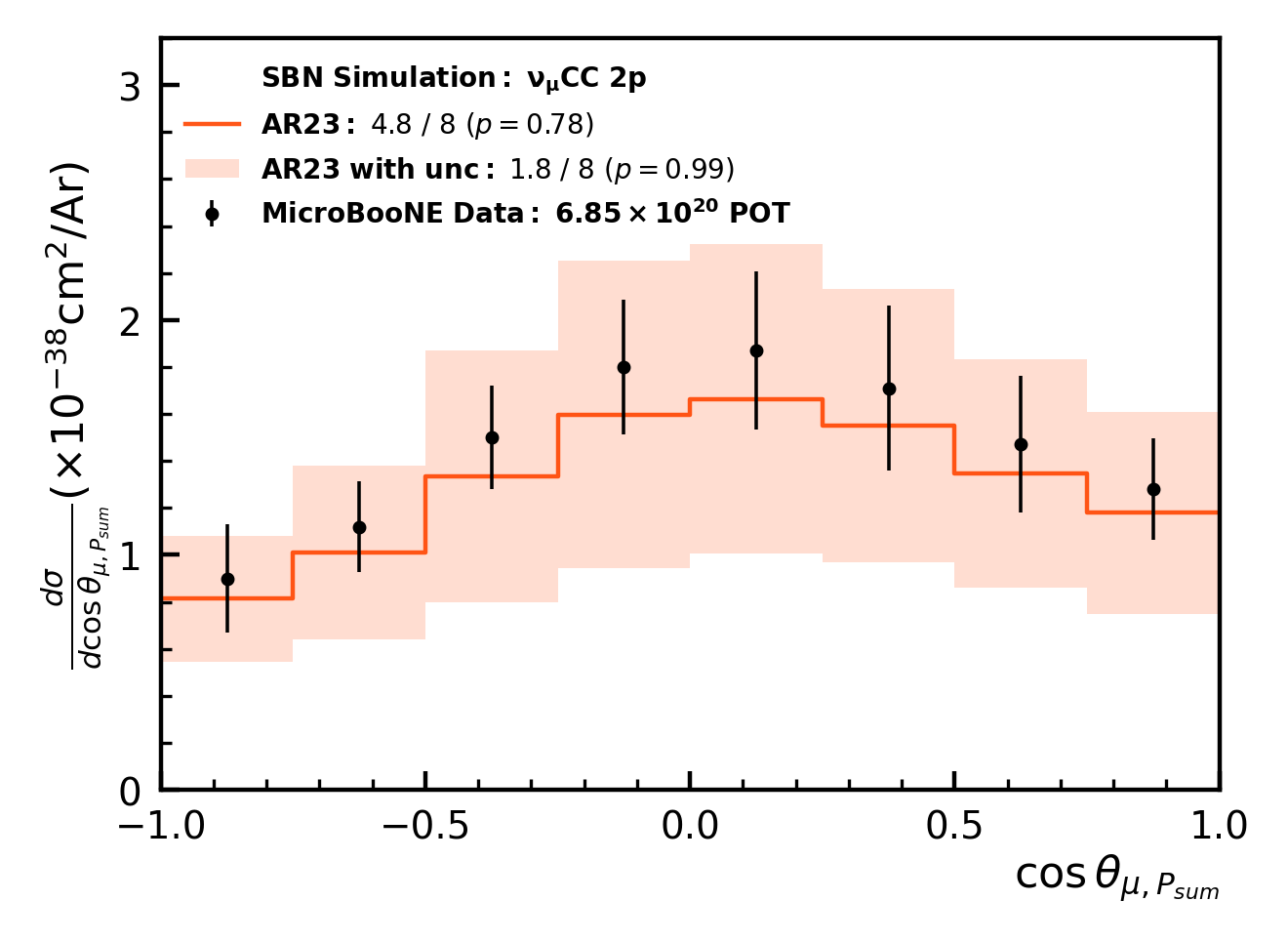}
\caption{The flux-integrated single-differential cross sections for the CC2p topology as a function of (left) $\delta p_{T}$, (center) $\cos(\theta_{p_{L},p_{R}})$, and (right) $\cos(\theta_{\mu,p_{\rm sum}})$~\cite{ABRATENKO2026140052}.
Generator configuration predictions are compared to data.
The error bars show the total uncertainty on the measurement at the 1$\sigma$, or 68\%, confidence level.
The red band shows the systematic uncertainty on \lstinline{AR23}.
The $\chi^{2}$/ndf and $p$-value are shown for both the covariance matrix on the MicroBooNE measurement alone and the MicroBooNE covariance along with the uncertainties in the SBN simulation presented here.
}
\label{ub_cc2p}
\end{figure*}

The TKI variables are defined in the plane transverse to the incoming neutrino direction. Let $\vec{p}_T^{\,\mu}$ and $\vec{p}_T^{\,p}$ denote the transverse components of the outgoing muon and leading proton momenta. The transverse momentum imbalance is
\begin{equation}
\delta \vec{p}_T = \vec{p}_T^{\,\mu} + \vec{p}_T^{\,p},
\end{equation}
with magnitude
\begin{equation}
\delta p_T = |\delta \vec{p}_T|.
\end{equation}
In the absence of nuclear effects and final-state interactions, $\delta p_T$ would vanish for quasi-elastic scattering on a nucleon at rest. Deviations from zero probe initial-state nucleon motion, multi-nucleon correlations, and final-state interactions.

The transverse boosting angle $\delta \alpha_T$ is defined as
\begin{equation}
\delta \alpha_T =
\arccos\!\left(
\frac{-\vec{p}_T^{\,\mu}\cdot \delta \vec{p}_T}
{|\vec{p}_T^{\,\mu}|\,|\delta \vec{p}_T|}
\right),
\end{equation}
which characterizes whether the hadronic system appears ``accelerated'' or ``decelerated'' relative to the lepton direction in the transverse plane. This observable is particularly sensitive to nuclear effects that modify the balance between the outgoing lepton and proton.

Predictions are compared to data using the full experimental covariance matrix.
The $\chi^2$ statistic is constructed as $\chi^2 = (\vec{d}-\vec{m})^T V^{-1} (\vec{d}-\vec{m})$,
where $\vec{d}$ and $\vec{m}$ denote the data and model prediction vectors, respectively, and $V$ is the total covariance matrix.
We report $\chi^2$/ndf values both using the published experimental covariance and using the sum of that covariance with the additional cross section uncertainties introduced in this work.
These predictions include the default \AR{23} prediction that has been modified to use the MINERvA axial form factors.
These comparisons establish that the reweighting framework is correctly implemented and that the \AR{23} prediction is not in gross tension with the published measurements.
Fig.~\ref{ub_cc1p_1d} presents the single-differential results, while Fig.~\ref{ub_cc1p_2d} shows the double-differential ones.
We note that the $\chi^{2}$ values obtained with the published MicroBooNE covariance are substantially lower than would be inferred from a visual comparison of the central values to the error bars, which correspond to the square root of the diagonal entries of $V$ alone.
This is a consequence of the strong bin-to-bin correlations present in $V$.
The MicroBooNE uncertainty budget is dominated by systematic contributions --- principally detector response, together with flux and cross section modeling --- which act coherently across bins.
Fig.~\ref{ub_cc2p} further tests the validity of the new uncertainty knobs and shows the kinematic distributions for two-proton events in the MicroBooNE detector~\cite{ABRATENKO2026140052}.
 The measurements are reported as functions of the transverse momentum
imbalance $\delta p_T$, the cosine of the opening angle between the two
protons $\cos(\theta_{p_L,p_R})$, and the cosine of the angle between the
muon and the vector sum of the proton momenta
$\cos(\theta_{\mu,p_{\rm sum}})$.

The proton--proton angular correlation is characterized by
\begin{equation}
\cos(\theta_{p_L,p_R}) =
\frac{
\vec{p}_{p_L}\cdot\vec{p}_{p_R}
}{
|\vec{p}_{p_L}|\,|\vec{p}_{p_R}|
},
\end{equation}
which probes nucleon--nucleon correlations and the dynamics of
two-nucleon emission. The variable
\begin{equation}
\cos(\theta_{\mu,p_{\rm sum}}) =
\frac{
\vec{p}_\mu \cdot
(\vec{p}_{p_L} + \vec{p}_{p_R})
}{
|\vec{p}_\mu|\,|\vec{p}_{p_L} + \vec{p}_{p_R}|
},
\end{equation}
with $\vec{p}_{p_{\rm sum}} = \vec{p}_{p_L} + \vec{p}_{p_R}$,
characterizes the overall momentum balance between the leptonic and
hadronic systems and provides sensitivity to multi-nucleon mechanisms and
final-state interactions.

The measurements are compared to generator predictions obtained with the \AR{23} configuration.
Statistical and total uncertainties
are evaluated at the $68\%$ confidence level, and the $\chi^{2}$/ndf values are computed using the published covariance matrix.

\begin{figure}[t]
\centering
\includegraphics[width=\linewidth]{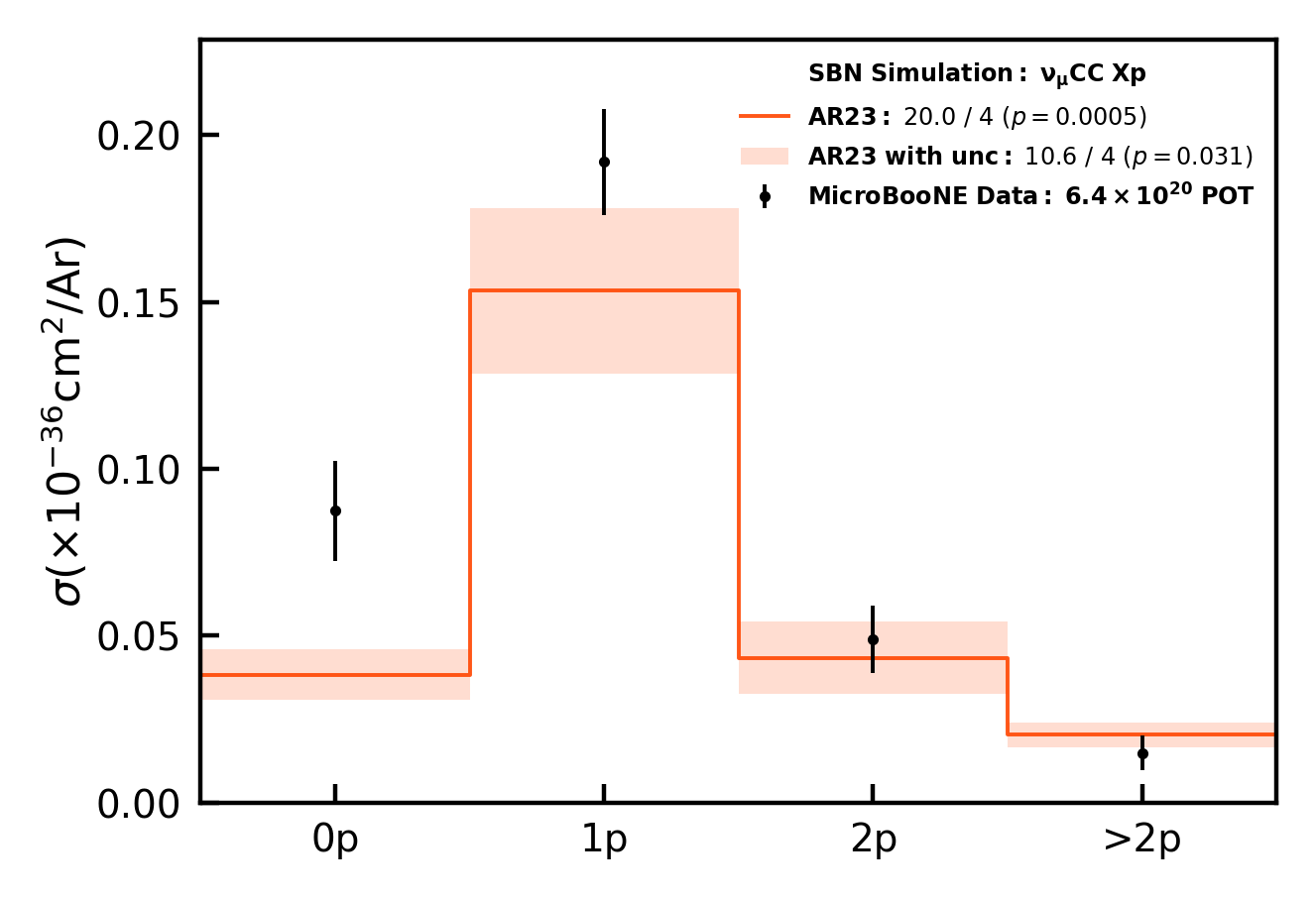}
\caption{
The flux-integrated single-differential cross sections for the CC inclusive topology as a function of proton multiplicity for the MicroBooNE inclusive measurement~\cite{PhysRevLett.133.041801}.
Generator configuration predictions are compared to data.
The error bars show the total uncertainty on the measurement at the 1$\sigma$, or 68\%, confidence level.
The red band shows the systematic uncertainty on \lstinline{AR23}.
The $\chi^{2}$/ndf and $p$-value are shown for both the covariance matrix on the MicroBooNE measurement alone and the MicroBooNE covariance along with the uncertainties in the SBN simulation presented here.
}
\label{ub_inclusive}
\end{figure}

The Wiener SVD unfolding technique is used in both $\nu_\mu$ CC1p and $\nu_\mu$ CC2p analyses~\cite{Tang_2017}.
The unfolding machinery returns the unfolded differential cross section and the corresponding uncertainties.
Apart from the unfolded result, an additional smearing matrix $A_{C}$ is obtained, which accounts for the regularization and bias of the measurement.
The corresponding $A_{C}$ matrix is applied to the true \AR{23} cross section predictions across all presented figures.
Regardless of the application of the regularization matrix, the $\chi^{2}$/ndf metric yields reasonable values that demonstrate good data/MC agreement, especially when the additional model uncertainties are considered.
This is not necessarily the case across all MicroBooNE measurements.
One example of higher $\chi^{2}/\mathrm{ndf}$ values is observed in the MicroBooNE inclusive measurement~\cite{PhysRevLett.133.041801} where the 0-proton channel is the driving force for the observed disagreement shown in Fig.~\ref{ub_inclusive}.
The 0-proton discrepancy is likely attributable to the GENIE FSI modeling and is discussed in more detail in Ref.~\cite{PhysRevLett.133.041801}, where an alternative event generator, GiBUU, is found to perform better.
This limits the validity of the uncertainty model presented and stresses the need to adapt and/or supplement it, for example with fake data studies, for specific analysis use cases in the future.
This limitation is particularly relevant for oscillation analyses relying on exclusive $1p$ or $Np$ final states, where migrations between proton-multiplicity categories can have a direct impact on the predicted event rates.
The observed discrepancies in the proton-multiplicity distributions therefore motivate dedicated validation studies, such as fake-data tests, to assess whether additional uncertainties are required for these specific analysis topologies.

Finally, we note that the MicroBooNE covariance matrices used in these comparisons include a cross section modeling component, which is correlated with the interaction uncertainties evaluated in this work.
Adding the two covariances, as is done for the ``AR23 with unc'' $\chi^{2}$ values, therefore double counts this shared contribution and yields a conservative (i.e., artificially large) total uncertainty.
A rigorous treatment would require the cross section component of the experimental covariance to be removed and replaced by the model uncertainties evaluated in this work, which is beyond the scope of this validation.

\section{Conclusion}
\label{sec:Conclusion}
This paper details the central value and systematic uncertainties developed for the Short-Baseline Neutrino Program with the underlying \AR{23} base model. The model detailed here applies a specific focus on charged-current interactions with no pions in the final state. It includes new development on a number of effects relevant for quasi-elastic scattering (such as the ground state, axial form factor, 1p1h-2p2h interference, and corrections to factorization), for multi-nucleon scattering (through shape uncertainties for MEC), and for final-state interactions. This model will be used to perform many of the first physics analyses in the SBN Program and also represents key developments in the modeling of neutrino-argon interactions relevant for DUNE.

\phantomsection
\section*{Acknowledgments}
\addcontentsline{toc}{section}{Acknowledgments}
We are grateful to many of our theory colleagues who played a critical advisory role in this development from outside the SBN Program. In particular, we would like to thank Noah Steinberg, Noemi Rocco, and Joshua Isaacson.

This document was prepared by the ICARUS and SBND collaborations using the resources of the Fermi National Accelerator Laboratory (Fermilab), a U.S. Department of Energy, Office of Science, HEP User Facility. Fermilab is managed by FermiForward Discovery Group, LLC, acting under Contract No. 89243024CSC000002.

ICARUS was supported by Istituto Nazionale di Fisica Nucleare (INFN, Italy), EU Horizon 2020 Research and Innovation Program under the Marie Sklodowska-Curie Grant Agreement Nos. 822185, 858199, and 101003460 and Horizon Europe Program research and innovation programme under the Marie Sklodowska-Curie Grant Agreement No. 101081478. Furthermore the support of CERN in the ICARUS detector overhauling within the Neutrino Platform framework, in the detector installation and commissioning, is acknowledged. ICARUS was also supported by the Anusandhan National Research Foundation (ANRF, India) under the Ramanujan Fellowship (Grant No. RJF/2025/000203) and by the research contract per Law 240/2010, Art. 24 (3)(a), and D.G.R. 693/2023 (REF. PA:2023-20090/RER—CUP:J19J23000730002) by FSE+ 2021–2027. The ICARUS Collaboration would like to thank the MINOS Collaboration for having provided the Side CRT panels as well as Double Chooz (University of Chicago) for the Bottom CRT panels.

The SBND Collaboration acknowledges the generous support of the following organizations: the U.S. Department of Energy, Office of Science, Office of High Energy Physics; the U.S. National Science Foundation; Los Alamos National Laboratory for LDRD funding, the Science and Technology Facilities Council (STFC), part of United Kingdom Research and Innovation (UKRI), the UKRI Future Leaders Fellowship (grant number MR/V022407/1), and The Royal Society; the Swiss National Science Foundation; the Spanish Ministerio de Ciencia, Innovacíon y Universidades (MICIU/ AEI/ 10.13039/ 501100011033) under grants No PRE2019-090468, CNS2022-136022, RYC2022-036471-I, PID2023-147949NB-C51 \& C53 and Comunidad
de Madrid (PEJ-2023-AI/COM-28399); the European Union’s Horizon 2020 research and innovation program under GA no 101004761 and the Marie Sklodowska-Curie grant agreements No 822185, 101081478, and 101003460; the São Paulo Research Foundation 1098 (FAPESP), the National Council of Scientific and Technological Development (CNPq) and Ministry of Science, Technology \& Innovations-MCTI of Brazil; the Minas Gerais research foundation (FAPEMIG), grants APQ-00544-23 and APQ-01249-24; the Anusandhan National Research Foundation (ANRF, India) under the Ramanujan Fellowship (Grant No. RJF/2025/000203).

\bibliography{cite}%

\onecolumngrid
\appendix

\section{List of Uncertainties}
\label{app:UncertaintyList}
Table~\ref{tab:SBNUncertainties} lists the set of systematic uncertainties compiled in the SBN interaction model. New developments from this work are referred to by their section number. The list also includes a large set of systematic uncertainties compiled from previous work~\cite{AndreopoulosEtAl_2015, GENIE:2021npt, MicroBooNE:2021ccs}.

\begin{table}
   \rowcolors{2}{gray!25}{white}
    \begin{tabular}{c  p{12cm} }
        \rowcolor{gray!10}
        Uncertainty & Description\\
        \hline
        \rowcolor{gray!10}
        \multicolumn{2}{c}{Quasi-Elastic Model}\\
        \hline
        VecFFCCQEshape & Vector form factor in CC QE interactions.\\
        CoulombCCQE & Coulomb corrections in CC QE interactions.\\
        SF q0bin0-4 &  Ground state model switch from correlated Fermi gas to $^{40}$Ar spectral function, in five bins (0-4) of $q_0$. Sec.~\ref{sec:GroundState}.\\
        HF q0bin0-4 &  Model switch from base (RPA) to HF QE treatment, in five bins (0-4) of $q_0$. Sec.~\ref{sec:Factorization}.\\
        HF-CRPA q0bin0-4 &  Model switch from HF to HF-CRPA QE treatment, in five bins (0-4) of $q_0$. Sec.~\ref{sec:Factorization}.\\
        QEIntf dial 0-5 &  Model switch to include QE interference enhancement, in six bins (0-5) of $q_0$. Sec.~\ref{sec:Interference}.\\
        MvA ZExp b1-b4 & 1st-4th principal components of $z$-expansion uncertainties on axial form factor from MINERvA measurement. Sec.~\ref{sec:AxialFormFactor}.\\
        Energy Shift & (Not a weight) Shift the reconstructed energy of 50\% of events by \SI{25}{\mega\electronvolt}$\times\text{\# struck nucleons}$. Sec.~\ref{sec:MissingEnergy}.\\
        \hline
        \rowcolor{gray!10}
        \multicolumn{2}{c}{Meson Exchange Currents}\\
        \hline
        NormCCMEC & Normalization uncertainty on charged-current MEC events.\\
        NormNCMEC & Normalization uncertainty on neutral-current MEC events.\\
        DecayAngMEC & Model switch on COM decay angle of MEC hadron pair.\\
        ValQ0Bin0-3 MECResponse & MEC shape model switch (SuSAv2 to Valencia) in four bins of $q_0$ (0-3). Sec.~\ref{sec:MEC}.\\
        MarQ0Bin0-3 MECResponse & MEC shape model switch (SuSAv2 to Martini) in four bins of $q_0$ (0-3). Sec.~\ref{sec:MEC}.\\
        \hline
        \rowcolor{gray!10}
        \multicolumn{2}{c}{Resonant Interactions}\\
        \hline
        MaCCRES & Axial mass variation in charged-current resonant scattering. \\
        MvCCRES & Vector mass variation in charged-current resonant scattering. \\
        MaNCRES & Axial mass variation in neutral-current resonant scattering. \\
        MvNCRES & Vector mass variation in neutral-current resonant scattering. \\
        Theta Delta2Npi & Reweight from isotropic to R/S prediction for the $\pi$ angular distribution from $\Delta \to N+\pi$.\\
        Theta Delta2NRad & Reweight from isotropic to R/S prediction for the $\gamma$ angular distribution from $\Delta \to N+\gamma$.\\
        RDecBR1eta & Scale factor for the branching fraction of $X + \eta$.\\
        RDecBR1gamma & Scale factor for the branching fraction of $X + \gamma$.\\
        \hline
        \rowcolor{gray!10}
        \multicolumn{2}{c}{Non-Resonant Pion Production}\\
        \hline
        $\nu/\overline{\nu}$, $p/n$, CC/NC, 1 or 2 $\pi$ & Uncertainty on non-resonant $\pi$ production in each of $\nu$ or $\overline{\nu}$, CC or NC, $p$ or $n$, 1 or 2 $\pi$ production. 16 total uncertainties.\\
        \hline
        \rowcolor{gray!10}
        \multicolumn{2}{c}{Deep Inelastic Scattering}\\
        \hline
         AhtBY & $A_{HT}$ higher twist parameter in Bodek-Yang model scaling $\xi_W$.\\
         BhtBY & $B_{HT}$ higher twist parameter in Bodek-Yang model scaling $\xi_W$.\\
         CV1uBY & $C_{\nu1u}$ u valence GRV98 PDF correction parameter in Bodek-Yang model.\\
         CV2uBY & $C_{\nu2u}$ u valence GRV98 PDF correction parameter in Bodek-Yang model.\\
        \hline
        \rowcolor{gray!10}
        \multicolumn{2}{c}{Coherent Pion Production}\\
        \hline
        NormCCCOH & Normalization on charged-current coherent pion production rate (100\%).\\
        NormNCCOH & Normalization on neutral-current coherent pion production rate (100\%).\\
        \hline
        \rowcolor{gray!10}
        \multicolumn{2}{c}{Neutral Current Elastic Scattering}\\
        \hline
        MaNCEL &  Axial mass in form factor for neutral-current elastic scattering.\\
        EtaNCEL &  Strange axial mass of the dipole form factor for neutral-current elastic scattering.\\
        \hline
        \rowcolor{gray!10}
        \multicolumn{2}{c}{Final State Interactions}\\
        \hline
        MFP pi & Mean free path of pions through the nucleus. \\
        FrCEx pi & Fraction of charge-exchange pion interactions. \\
        FrInel pi & Fraction of inelastic pion interactions. \\
        FrAbs pi & Fraction of absorption pion interactions. Validated in Sec.~\ref{sec:PionAbsorption}.\\
        FrPiProd pi & Fraction of pion-production pion interactions. \\
        MFP (LoE, M1E, M2E, HiE) N & Nucleon mean free path, split into four bins of nucleon kinetic energy (20\%, KE bins: (0, 150, 300, 600, $\infty$)~\si{MeV}). Sec.~\ref{sec:NFSI}.\\
        FrG4 (LoE, M1E, M2E, HiE) N & Interaction channel model switch from hA to G4, split into four bins of nucleon kinetic energy (same as MFP). Sec.~\ref{sec:NFSI}.\\
        FrINCL (LoE, M1E, M2E, HiE) N & Interaction channel model switch from hA to INCL, split into four bins of nucleon kinetic energy (same as MFP). Sec.~\ref{sec:NFSI}.\\
        QuasiDeuteronFraction & $\pi$ Absorption quasi-deuteron process fraction. Sec.~\ref{sec:QuasiDeuteron}.
    \end{tabular}
    \caption{List of systematic uncertainties used in the SBN neutrino interaction uncertainty model. The short identifier of each uncertainty is listed, as well as a short description of each. Where relevant, the section detailing the systematic uncertainty is specified. Other systematic uncertainties are available from previous work associated with the GENIE event generator; see Sec.~\ref{sec:Ar23}.}
    \label{tab:SBNUncertainties}
\end{table}

\end{document}